%% file: BETTAIBI_CAMWA.tex
\documentclass[preprint,12pt]{elsarticle}

\usepackage{amsmath,amssymb,amsthm,bm,booktabs,graphicx}
\usepackage{microtype}
\usepackage{xr-hyper}
\usepackage[hidelinks]{hyperref}
\newtheorem{theorem}{Theorem}
\newtheorem{lemma}{Lemma}
\newtheorem{proposition}{Proposition}
\newtheorem{corollary}{Corollary}
\theoremstyle{definition}
\newtheorem{definition}{Definition}
\theoremstyle{remark}
\newtheorem{remark}{Remark}

\biboptions{sort&compress}
\journal{Computers \& Mathematics with Applications}

\makeatletter
\def\ps@pprintTitle{%
  \let\@oddhead\@empty
  \let\@evenhead\@empty
  \let\@oddfoot\@empty
  \let\@evenfoot\@empty}
\makeatother
\begin{document}

\begin{frontmatter}

\title{Nyquist damping and Darcy pressure mobility in TRT lattice Boltzmann schemes with stiff drag}

\author[1]{Soufiene Bettaibi\corref{cor1}}
\ead{soufiene.bettaibi@uir.ac.ma}
\ead{Bettaibisoufiene@gmail.com}
\cortext[cor1]{Corresponding author.}

\address[1]{Renewable Energy and Advanced Materials Laboratory (LERMA), International University of Rabat (UIR), Rocade Rabat-Salé, 11100 Sala Al Jadida, Morocco}

\begin{abstract}
We derive an exact relation between the staggered Nyquist residual and
the long-wavelength Darcy pressure mobility for linear two-relaxation-time
lattice Boltzmann schemes on D2Q9. For local, wavenumber-independent
one-step residual corrections of the stated form, the relation gives
a quantitative lower bound on the persistence of staggered momentum.
With the standard pressure equilibrium and exact Darcy mobility, the
bound excludes a geometric damping rate uniform in drag stiffness under
the stated boundedness hypotheses. We construct an exponentially damped
collision with a pressure-equilibrium coefficient determined by exact
Darcy mobility. Its homogeneous and staggered momentum factors decay in
magnitude as $e^{-z}$, where $z$ is the dimensionless drag. In a
pressure-driven start from rest, the first-step face flux divided by
the discrete steady Darcy flux for the same density difference is
$z/2$ for the trapezoidal schemes and $\tanh(z/2)$ for the proposed
collision. A separate force-driven channel test at $z=200$ gives
successive face-flux errors of $+93.89\%$ and $-88.08\%$ for Guo forcing
with bounce-back walls. The proposed collision rapidly approaches its
steady flux, which retains a viscosity-dependent wall bias. For
lattice-aligned one-dimensional Darcy interfaces, a conservative link
correction restores continuity of physical pressure across a permeability
jump. The results identify the conditions for rapid stiff-mode damping
and delimit the resulting trade-off in face-flux accuracy.
\end{abstract}


\end{frontmatter}

\section{Introduction}
\label{sec:introduction}

We study whether a local correction to a two-relaxation-time (TRT)
lattice Boltzmann scheme can damp grid-scale momentum rapidly while
preserving the Darcy response to a pressure gradient. In the Brinkman
equation, the drag $-(\nu/K)\bm u$ represents the resistance of a porous
medium of permeability $K$. Its dimensionless rate per time step is
$z=\nu_L/(\mathrm{Da}\,N^2)$, where $\mathrm{Da}=K/L^2$ and $N$ is the
number of lattice intervals per reference length $L$. The drag can
therefore be stiff at fixed resolution. For example, $\nu_L=0.1$,
$N=50$ and $\mathrm{Da}=10^{-6}$ give $z=40$. Trapezoidal forcing
gives the homogeneous momentum factor $R(z)=(1-z/2)/(1+z/2)$, which
approaches $-1$. This sign alternation and its weak damping motivate
the analysis of the staggered momentum mode and of the mass actually
transported across lattice faces.

In the linear D2Q9 setting considered here, the homogeneous momentum
factor $A$ determines both the staggered amplification factor $-A$ and
the long-wavelength pressure mobility
$D_p=\tfrac12\eta(1+A)/(1-A)$ of the base collision--streaming operator
$G_z$, where $\eta$ is the pressure-equilibrium coefficient
(Proposition~\ref{prop:pressure-diffusivity}). For a one-step residual
correction $T_z=I+D_z(G_z-I)$ with $D_z$ independent of the wavenumber,
these facts give an exact identity on the staggered momentum vector
$\bm v$ (Corollary~\ref{cor:mobility-nyquist}):
\begin{equation*}
 [T_z(\pi,0)-I]\,\bm v=\frac{2D_p}{\eta}\,[T_z(\bm0)-I]\,\bm v .
\end{equation*}
With $\eta=c_s^2$ and exact Darcy mobility $D_p=c_s^2/z$, the
coefficient on the right is $2/z$. Theorem~\ref{thm:local-no-go}
uses this relation and specifies the boundedness hypotheses for a
lower bound on the persistence of the staggered mode. It rules out
geometric damping uniform in $z$ within the stated class of
corrections. The class of base collisions includes Guo forcing and
the Brinkman-force schemes BF and IBF.

The construction suggested by this identity is to combine exact
exponential damping $A=e^{-z}$ with the pressure-equilibrium
coefficient $\eta(z)=c_s^2\,2\tanh(z/2)/z$ required by the mobility
constraint. The resulting expGuo-P scheme recovers $D_p=c_s^2/z$
and damps both momentum modes (Section~\ref{sec:expGuoP}). Manipulating
$\eta$ also changes how density represents physical pressure across
a permeability jump. We derive a conservative link correction that
restores pressure continuity and gauge invariance at aligned
one-dimensional Darcy interfaces (Section~\ref{sec:interface}).
The analysis of the shear coefficient and the wall layer sets out
the limitations of the construction
(Sections~\ref{sec:expGuoP} and~\ref{sec:wall}).

The primary numerical diagnostic is the face flux, which counts the
mass carried by populations across fluid--fluid links
(Section~\ref{sec:model-observables}). In a periodic Darcy column
released from a density perturbation at rest, the first-step face
flux divided by the discrete steady Darcy flux for the same density
difference is $z/2$ for trapezoidal forcing and $\tanh(z/2)$ for
expGuo-P. We also compare the time-dependent flux with a separate
step-integrated continuum reference. In a channel started by a body
force at $z=200$, Guo forcing with bounce-back walls gives face-flux
errors of $+93.89\%$ and $-88.08\%$ on the first two steps, while
errors inferred from the reconstructed nodal velocity are of order
$1\%$. The exponential scheme rapidly approaches its steady bias.
That bias depends on lattice viscosity, and the trapezoidal schemes
give more accurate steady fluxes in the strongly stiff channels
tested (Section~\ref{sec:validation}).

\paragraph{Relation to prior work}
The long-wave hydrodynamic response and steady Brinkman solutions
of TRT schemes build on
Refs.~\cite{GuoZhengShi2002,GuoZhao2002,GinzburgVerhaegheDHumieres2008TRT,
Ginzburg2008Brinkman,GinzburgSilvaTalon2015,SilvaTalonGinzburg2017,
PostmaSilva2020}. Staggered invariants and fractional propagation
are established in
Refs.~\cite[Sec.~5.4]{GinzburgVerhaegheDHumieres2008TRT} and
\cite{Qian1997Fractional}. Bellotti~\cite{Bellotti2024Parasitic}
analysed parasitic modes and their role in the convergence of
lattice Boltzmann and multi-step finite-difference schemes. We
focus on a different question, the relation between one
stiff-drag Nyquist mode and a prescribed Darcy mobility at fixed
lattice resolution. Dellar~\cite[Secs.~6, 8--9]{Dellar2013}
compared trapezoidal and exponential factors for linear drag and
showed that exact collision integration can alter the hydrodynamic
response once combined with streaming. Adjustable pressure
equilibria have been used in preconditioned, volume-averaged and
heterogeneous porous-media schemes
\cite{MengWangYangGuo2018,LiuZhangMinWu2025,GusevKarlin2026}. Here
the Darcy mobility identity determines the pressure coefficient
when the exponential momentum factor is prescribed. The relation
to hydrodynamic refinement, volume penalization and other spectral
analyses is discussed in Section~\ref{subsec:scope-prior}.

\input{sec2_model_observables}

\input{sec3_spectral_obstruction}

\input{sec4_exponential_collision}

\input{sec5_interface}

\input{sec6_wall_layer}

\input{sec7_verification}

\input{sec8_9_scope_conclusions}

\section*{CRediT authorship contribution statement}
\textbf{Soufiene Bettaibi}: Conceptualization, Methodology, Formal analysis, Software, Validation, Investigation, Visualization, Writing – original draft, Writing – review \& editing.

\section*{Declaration of Competing Interests}
The author declares that he has no known competing financial interests or personal relationships that could have appeared to influence the work reported in this paper.

\section*{Funding}
This research did not receive any specific grant from funding agencies in
the public, commercial, or not-for-profit sectors.

\section*{Data and code availability}
All Python scripts and data needed to reproduce the tables and figures
of this article are archived in a versioned Zenodo repository (\href{https://doi.org/10.5281/zenodo.24861866}{doi:10.5281/zenodo.24861866}).
During peer review, the files are available to the editors and referees
through a restricted-access link; they will be made public upon
acceptance. The archive contains a
result-to-script manifest, the archived numerical outputs, the software
environment and SHA-256 checksums; a single command (\texttt{python
run\_all.py}) regenerates the results and compares them automatically
with the archived data; its manifest lists the script behind each result.

\section*{Declaration of generative AI and AI-assisted technologies in the manuscript preparation process}
During the preparation of this work the author used AI in order to draft and proofread parts of the text and to check equations symbolically. After using this tool, the author reviewed and edited the content as needed and takes full responsibility for the content of the published article.

\bibliographystyle{elsarticle-num}
\bibliography{references}

\end{document}


\begin{center}
{\Large Supplementary Material for}\\[4pt]
{\large\bfseries Nyquist damping and Darcy pressure mobility in TRT lattice Boltzmann schemes with stiff drag}\\[8pt]
Soufiene Bettaibi\\
Renewable Energy and Advanced Materials Laboratory (LERMA), International University of Rabat (UIR), Morocco
\end{center}

\noindent Equation, proposition, figure and table numbers without the prefix S refer to the main article.

\section{Proof of Proposition~5}
\label{supp:layer-proof}

\begin{proof}
In the $y$-symmetric sector write
$E=f_E$, $W=f_W$, $D_E=f_{NE}=f_{SE}$ and
$D_W=f_{NW}=f_{SW}$. The equations with $c_x=0$ imply
$f_0=e_0\rho'$ and $f_N=f_S=e_N\rho'$; hence
$H:=\eta\rho'=E+W+2(D_E+D_W)$ and
$j=E-W+2(D_E-D_W)$. The four remaining collision equations are
\begin{align*}
 E^\star&=\tfrac{s+t}{2}E+\tfrac{s-t}{2}W
          +\tfrac{1-s}{3}H+\tfrac{A-t}{3}j,\\
 W^\star&=\tfrac{s-t}{2}E+\tfrac{s+t}{2}W
          +\tfrac{1-s}{3}H-\tfrac{A-t}{3}j,\\
 D_E^\star&=\tfrac{s+t}{2}D_E+\tfrac{s-t}{2}D_W
          +\tfrac{1-s}{12}H+\tfrac{A-t}{12}j,\\
 D_W^\star&=\tfrac{s-t}{2}D_E+\tfrac{s+t}{2}D_W
          +\tfrac{1-s}{12}H-\tfrac{A-t}{12}j.
\end{align*}
Let $C_4$ be their $4\times4$ matrix. Direct expansion of the
stationary streaming determinant gives the exact factorization
\begin{equation}
 \begin{split}
 &\mu^2\det\!\left[\operatorname{diag}(\mu,\mu^{-1},\mu,\mu^{-1})-C_4\right]\\
 &\qquad=\frac{1+A}{4}(\mu-1)^2
 \left[(s+t)(\mu^2+1)-2(1+st)\mu\right].
 \end{split}
 \label{eq:interface-det-factor}
\end{equation}
The double root $\mu=1$ represents the constant and affine Darcy
solutions. The remaining factor yields
Eq.~(29). Finally,
$4\Lambda=(1+s)(1+t)/[(1-s)(1-t)]$ yields
Eq.~(30) when $s+t\ne0$.
\end{proof}

\section{Two one-parameter wall closures}
\label{supp:closures}

\subsection{A closure that corrects $U$ but not the transported mass}
\label{subsec:wall-kappa-star}

Proposition~8 suggests a wall closure. In the
transverse sector the steady half-channel profile is
$U_n=u_D+\tfrac{1+A}{2}J_b\,\mu^n$ with a single decaying root $\mu$, so a
one-parameter wall condition fixes the amplitude $J_b$. We added, after
streaming at the wall node, a conservative transfer $+a$ and $-a$ to the two
diagonal populations entering the fluid, with $a=\kappa U_0$. Matching the
first nodal value to the Brinkman target gives a closed form
$\kappa^\ast(z,\nu_L,\Lambda)$ (Section~\ref{app:transverse}), independent of $N_y$ when the
layers do not overlap, with $\kappa^\ast\to1/6$ as $z\to\infty$, i.e.\ a
moving-wall bounce-back on the diagonals with wall velocity equal to $U_0$.

The closure achieves exactly what it targets: $U_0$ equals the
Brinkman value and $\sum_yU_x$ becomes exact (machine precision at
$z=2000$). The transported mass, however, deteriorates
(Table~\ref{tab:kappa-star}).
\begin{table}[htbp]
\centering
\caption{Wall-velocity closure $\kappa^\ast$: face-flux error $J$ and nodal flux $\sum_yU_x$.}
\label{tab:kappa-star}
\begin{tabular}{@{}rrrrr@{}}
\toprule
$N_y$ & $z$ & expGuo-P/BB, $J$ & with $\kappa^\ast$, $J$ & with $\kappa^\ast$, $\sum_yU_x$ \\
\midrule
16 & 2    & $-0.535\%$ & $-0.604\%$ & $+0.10\%$ \\
16 & 20   & $-1.48\%$  & $-2.07\%$  & $+0.0009\%$ \\
16 & 2000 & $-1.49\%$  & $-2.08\%$  & $0$ \\
64 & 2000 & $-0.374\%$ & $-0.521\%$ & $\approx0$ \\
\bottomrule
\end{tabular}
\end{table}
The transfer injects at the wall node an $x$-momentum, of order $u_D/6$
per wall row at large $z$, that appears in $\bm U$ without being carried
across faces in the same proportion. Local mass conservation,
$\sum_i\Delta f_i=0$, does not imply equality between $\sum_yU_x$ and the
face flux. This closure is therefore an observable correction, not a
transport correction, and is not retained.

\subsection{A closure targeting the face flux}
\label{subsec:wall-kappa-J}

Within the same one-parameter family, the amplitude can instead be chosen
so that the face flux equals $Q_{\rm ref}^{\rm disc}$. By linearity,
$J(a)=J(0)+\mathcal R_Ja$ and $U_0(a)=U_0(0)+\mathcal R_Ua$; the flux target
gives $a_J$ and $\kappa_J=a_J/U_0(a_J)$.

$\kappa_J$ is local (independent of $N_y$ to $10^{-8}$) and makes the
face flux exact where the correction amplitude exists, but fails on
the remaining criteria:
\begin{itemize}
\item the flux response $\mathcal R_J$ changes sign near $z\approx1.6$
 ($+0.093$ at $z=1.5$, $-0.196$ at $z=2$). Where
 $\mathcal R_J=0$ and $J_{\rm ref}^{\rm disc}\ne J(0)$, the required
 amplitude $a_J=(J_{\rm ref}^{\rm disc}-J(0))/\mathcal R_J$ is
 undefined and diverges upon approach. This does not by itself
 establish a pole of $\kappa_J=a_J/U_0(a_J)$; a separate zero of its
 denominator would have to be shown;
\item at $z=2$ the time-stepping operator is unstable (spectral radius
 $1.32$--$1.35$ for $k_x=0,\pi/2,\pi$);
\item at $z=20$ and $2000$ it is stable but reintroduces eigenvalues with
 negative real part of modulus $0.979$ and $0.989$, against $0.25$ for
 expGuo-P/BB, i.e.\ precisely the weakly damped oscillation that the
 construction removes; $U_0$ is then about $0.54$ of its target.
\end{itemize}
The tested flux-targeted one-parameter closure therefore does not
provide a viable remedy across the investigated drag range: its required
amplitude ceases to be defined where the face-flux response vanishes,
and it is unstable or poorly damped in other tested regimes. This is a
negative result for this construction, not a universal
impossibility theorem for all diagonal one-parameter closures or D2Q9
boundary conditions. Multi-parameter and flux-designed conditions in
the spirit of~\cite{SilvaTalonGinzburg2017} lie beyond this work.

\section{Sensitivity of the channel start to $\nu_L$ and $\Lambda$}
\label{supp:sensitivity}

For the sudden start of Section~7.4
($z=200$, $N_y=16$), the face-flux errors against $Q_{\rm exact}(t_{n+1})$
are given in Table~\ref{tab:sensitivity}.
\begin{table}[ht]
\centering
\caption{Sensitivity of the body-force sudden start ($z=200$, $N_y=16$):
face-flux error against $Q_{\rm exact}(t_{n+1})$.}
\label{tab:sensitivity}
\small
\begin{tabular}{@{}rrrrrr@{}}
\toprule
 & & \multicolumn{2}{c}{Guo/BB} & \multicolumn{2}{c}{expGuo-P/BB} \\
\cmidrule(lr){3-4}\cmidrule(l){5-6}
$\nu_L$ & $\Lambda$ & $n=1$ & $n=39$ & $n=1$ & $n=39$ \\
\midrule
0.01 & 1/12 & $-83.9\%$ & $+4.6\%$  & $+0.73\%$ & $-0.25\%$ \\
0.01 & 3/16 & $-83.4\%$ & $+4.6\%$  & $+0.95\%$ & $-0.17\%$ \\
0.01 & 1/4  & $-83.3\%$ & $+4.6\%$  & $+1.00\%$ & $-0.15\%$ \\
0.1  & 1/12 & $-89.2\%$ & $-24.1\%$ & $-1.96\%$ & $-1.92\%$ \\
0.1  & 3/16 & $-88.1\%$ & $-23.9\%$ & $-1.41\%$ & $-1.49\%$ \\
0.1  & 1/4  & $-87.7\%$ & $-23.9\%$ & $-1.22\%$ & $-1.34\%$ \\
0.5  & 1/12 & $-93.7\%$ & $-36.4\%$ & $-4.24\%$ & $-5.65\%$ \\
0.5  & 3/16 & $-93.1\%$ & $-35.9\%$ & $-3.96\%$ & $-5.10\%$ \\
0.5  & 1/4  & $-92.9\%$ & $-35.8\%$ & $-3.82\%$ & $-4.84\%$ \\
\bottomrule
\end{tabular}
\end{table}
The first step is $+93.9\%$ (Guo/BB) and $-2.08\%$ (expGuo-P/BB) in all
cases. The expGuo-P/BB value at $n=39$ equals its steady value to the
digits shown, i.e.\ the frozen wall deficit of
Proposition~8 evaluated at the corresponding
$(\nu_L,\Lambda)$; it grows with $\nu_L$, from $-0.17\%$ to $-5.10\%$ at
$\Lambda=3/16$, while Guo/BB remains within $0.13\%$ at steady state. The transient advantage
of expGuo-P/BB therefore comes with a steady wall bias that must be
weighed against $\nu_L$ and $N_y$.

\section{Oscillatory driving: frequency response of the face flux}
\label{supp:oscillatory}

Following~\cite[Sec.~4]{GinzburgVerhaegheDHumieres2008Hydro},
time-periodic force- and pressure-driven channel tests are used here to
probe the stiff homogeneous branch through the face flux.
The channel of Section~7.3 ($N_y=16$,
$\nu_L=0.1$, $\Lambda=3/16$, halfway bounce-back) is driven from rest by the
uniform forcing $g(t)=g_0\cos\omega t$, $\omega=2\pi/P$; in the incompressible
limit this represents a uniform oscillating pressure gradient (in the
scheme the force--pressure correspondence is established only at steady
state, Section~6). The exact periodic solution is
$u=\mathrm{Re}[\hat u(y)e^{\mathrm i\omega t}]$ with
$(\mathrm i\omega+z)\hat u-\nu_L\hat u''=g_0$, $\hat u(0)=\hat u(N_y)=0$; the
reference is the nodal sum $\sum_n\hat u(n+\tfrac12)$, averaged over each
step, since the face flux of step $n\to n+1$ is a transported mass.

In the homogeneous core (walls ignored), the post-collision momentum
obeys $j^\star_n=Aj^\star_{n-1}+Bg_n$. For a point-sampled input
$g_n=g_0e^{\mathrm i\omega n}$ its periodic response has amplitude
$|B|g_0/|e^{\mathrm i\omega}-A|$, while the continuous equation
$\mathrm dj/\mathrm dt+zj=g_0e^{\mathrm i\omega t}$, averaged over a step, has
amplitude $g_0\,\mathrm{sinc}(\omega/2)/\sqrt{z^2+\omega^2}$ with
$\mathrm{sinc}(x)=\sin x/x$. The core gain is therefore
\begin{equation}
 \mathcal G(z,\omega)=\frac{|B|\sqrt{z^2+\omega^2}}
 {|e^{\mathrm i\omega}-A|\,\mathrm{sinc}(\omega/2)},
 \label{eq:oscillatory-gain}
\end{equation}
and, for fixed $0<\omega<\pi$ as $z\to\infty$,
\begin{equation}
 \mathcal G\;\longrightarrow\;
 \begin{cases}
 \dfrac{\omega}{\sin\omega}, & \text{Guo, IBF } (A=R(z)\to-1),\\[8pt]
 \dfrac{\omega/2}{\sin(\omega/2)}, & \text{expGuo-P } (A=e^{-z}\to0),
 \end{cases}
 \label{eq:oscillatory-response}
\end{equation}
with low-frequency errors $\omega^2/6$ and $\omega^2/24$. The limiting
point-forced Guo gain diverges as $\omega\to\pi$ after $z\to\infty$; for each
fixed $z$ it is finite ($\mathcal G=\tfrac\pi4\sqrt{z^2+\pi^2}$ at
$\omega=\pi$ as a phasor limit; a real cosine sampled at mid-steps vanishes
identically at $P=2$, so the formulas are meant for $0<\omega<\pi$).

This amplification depends on the time quadrature of the force, not
only on the spectrum. Keeping the Guo collision (same $A=R(z)$, same
eigenvalues) but feeding the endpoint average
$\bar g_n=\tfrac12[g(t_n)+g(t_{n+1})]$ multiplies the input by
$\cos(\omega/2)$, and the stiff limit becomes
$\cos(\omega/2)\,\omega/\sin\omega=(\omega/2)/\sin(\omega/2)$, the expGuo-P
value. What the quadrature cannot change is the weakly damped homogeneous
mode $R(z)\to-1$, which governs the memory of the initial state. The
point sampling $g(t_n)$ versus $g(t_{n+1/2})$ only shifts the phase; with
$g(t_n)$ for Guo/IBF and $g(t_{n+1/2})$ for expGuo-P the phase errors are
below $0.08$~rad for $P\ge4$ and $0.015$~rad for $P\ge20$ (the endpoint
average adds a phase shift $\omega/2$).

\begin{figure}[ht]
 \centering
 \includegraphics[width=0.75\textwidth]{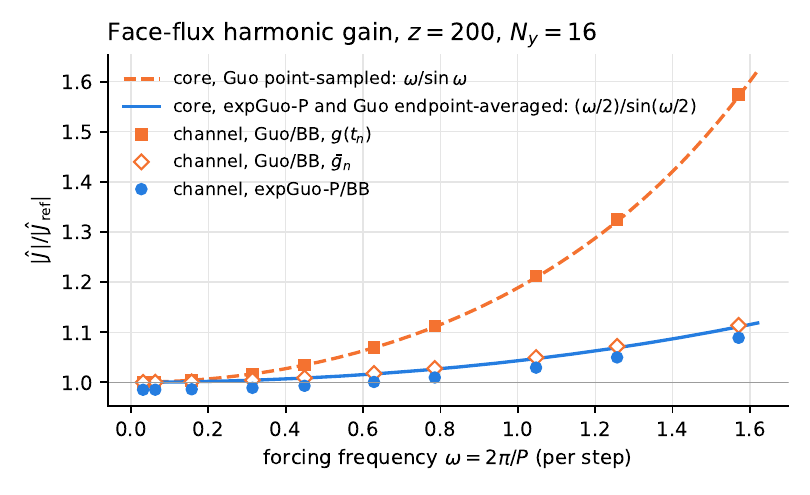}
 \caption{Harmonic gain $|\hat J|/|\hat J_{\rm ref}|$ of the face flux
 under sinusoidal forcing ($z=200$, $N_y=16$, $\nu_L=0.1$, $\Lambda=3/16$),
 against the step-averaged nodal reference. Curves: stiff-limit core gains
 $\omega/\sin\omega$ (Guo, point-sampled force) and
 $(\omega/2)/\sin(\omega/2)$ (expGuo-P, and Guo with endpoint-averaged force).
 Symbols: full channel with halfway bounce-back. The expGuo-P points lie
 about $1.5\%$ below their curve at long periods, which is the frozen wall
 deficit of Proposition~8.}
 \label{fig:oscillatory}
\end{figure}

Table~\ref{tab:oscillatory} gives the amplitude error of the
face-flux harmonic in the periodic regime of the full channel, and the
transient length, defined as the first step $n$ (counting the first step
as $n=0$) after which $|J_m-J_m^{\rm per}|<0.01\,|\hat J|$ for all $m\ge n$,
where $\hat J$ is the amplitude of the periodic harmonic; $0$ means that the
criterion holds from the first step.
\begin{table}[ht]
\centering
\small
\caption{Oscillatory driving ($N_y=16$, $\nu_L=0.1$, $\Lambda=3/16$):
amplitude error (\%) of the face-flux harmonic against the step-averaged
nodal reference; in brackets, the core gain of
Eq.~\eqref{eq:oscillatory-gain} at the same $z$; last column, transient
length in steps (Guo point\,/\,Guo endpoint-averaged\,/\,expGuo-P).}
\label{tab:oscillatory}
\setlength{\tabcolsep}{3pt}
\begin{tabular}{@{}rrrrrr@{}}
\toprule
$z$ & $P$ & Guo/BB, $g(t_n)$ & Guo/BB, $\bar g_n$ & expGuo-P/BB & transient \\
\midrule
200 & 4 & $+57.5$ $[+57.1]$ & $+11.3$ $[+11.1]$ & $+8.87$ $[+11.1]$ & 130\,/\,142\,/\,0 \\
200 & 6 & $+21.2$ $[+20.9]$ & $+4.93$ $[+4.72]$ & $+2.93$ $[+4.72]$ & 137\,/\,142\,/\,0 \\
200 & 20 & $+1.67$ $[+1.66]$ & $+0.42$ $[+0.41]$ & $-1.11$ $[+0.41]$ & 142\,/\,142\,/\,0 \\
200 & 200 & $+0.00$ $[+0.02]$ & $-0.01$ $[+0.00]$ & $-1.49$ $[+0.00]$ & 142\,/\,142\,/\,0 \\
20 & 6 & $+20.8$ $[+20.9]$ & $+4.65$ $[+4.69]$ & $+3.08$ $[+4.86]$ & 19\,/\,20\,/\,0 \\
20 & 20 & $+1.52$ $[+1.66]$ & $+0.27$ $[+0.41]$ & $-1.08$ $[+0.42]$ & 20\,/\,20\,/\,0 \\
20 & 200 & $-0.15$ $[+0.02]$ & $-0.16$ $[+0.00]$ & $-1.48$ $[+0.00]$ & 20\,/\,20\,/\,0 \\
\bottomrule
\end{tabular}
\end{table}
IBF/BB stays within $1.3\%$ of Guo/BB in amplitude, with transients of
$159$--$173$ steps at $z=200$. The full-channel values follow the core
gains; for expGuo-P the frozen wall deficit of about $-1.5\%$
(Proposition~8) is a good approximation at long
periods but not an exact constant shift ($+9.4\%$ predicted against
$+8.9\%$ measured at $P=4$). With the endpoint-averaged force, the large
amplitude errors of the point-forced Guo test disappear: they are a
quadrature effect. Guo/BB is then more accurate than expGuo-P/BB for
$P\ge20$, where the latter is dominated by its wall bias, and slightly less
accurate for $P\le6$ ($+4.9\%$ against $+2.9\%$ at $P=6$, $z=200$), where
that bias partly offsets the common over-response. Changing the quadrature
of the prescribed forcing does not alter the homogeneous amplification
factor $R(z)$. In the tested configurations the resulting slow relaxation
persists for both point sampling and endpoint averaging (about $140$ steps
at $z=200$ for Guo/BB), whereas expGuo-P/BB satisfies the transient
criterion from the first step; the amplitude with which the transient is
excited may still depend on the quadrature and on the initialization. The comparison of a step-averaged continuous reference with a flux
built from discrete populations is itself a modelling choice, so the
residual $\omega^2/24$ also reflects the reconstruction of a transported
mass from one time sample. Against the integrated reference $Q_{\rm ref}^{\rm cont}$ the
same trends hold (data in the reproduction package).
Figure~\ref{fig:oscillatory} compares the measured face-flux gains at
$z=200$ with the two core gains over $P=4$--$200$.

\section{Spectral sampling protocol}
\label{app:spectral}

Fourier matrices $G_z(\bm k)=S(\bm k)C_z$ are assembled column by column
from the collision of Definition~1. Unless stated otherwise,
$\bm k=k(\cos\theta,\sin\theta)$ with 13 angles $\theta\in[0,\pi/4]$ and
rays covering the fundamental triangle $0\le k_y\le k_x\le\pi$ up to the
edge $k_x=\pi$, with 800 values per ray (Section~7.1).
Along each direction the pressure (density) branch is tracked continuously
from $\lambda=1$ at $\bm k=\bm0$, by selecting at each $k$ the eigenvalue
nearest to the previous one; the tables report the largest modulus among
all other eigenvalues, irrespective of sign or phase. Finite channels are assembled as
sparse operators with halfway bounce-back and, where stated, with the
link and wall transfers added to the post-streaming state, their
coefficients being computed from the pre-collision state of the same
step (Section~5.3).
These samples do not constitute a uniform stability proof.

\section{Transverse recurrence and the wall coefficients}
\label{app:transverse}

\paragraph{Recurrence}
For a channel uniform in $x$ and odd under $x\mapsto-x$, let
$q_0=f_E-f_W$, $q_+=f_{NE}-f_{NW}$, $q_-=f_{SE}-f_{SW}$ and
$j=q_0+q_++q_-$. The collision of Definition~1 gives
\begin{align}
 q_0^\star&=t\,q_0+\tfrac23(A-t)\,j+\tfrac23Bg,\\
 q_\pm^\star&=\tfrac12\bigl[t(q_++q_-)\pm s(q_+-q_-)\bigr]+\tfrac16(A-t)\,j+\tfrac16Bg,
\end{align}
with stationary streaming $q_0(n)=q_0^\star(n)$,
$q_+(n+1)=q_+^\star(n)$, $q_-(n-1)=q_-^\star(n)$. For a mode
$\propto\mu^n$ normalized by $j=1$,
\begin{equation}
 m=\frac{3-t-2A}{3(1-t)},\qquad m^\star=A-\frac{2(A-t)}{3(1-t)},\qquad
 d=\frac{m^\star-\mu m}{\mu-s},
\end{equation}
and $\mu$ solves $Q\mu^2-P\mu+Q=0$ with $P=2(sm^\star+m)$,
$Q=sm+m^\star$. The decaying root is evaluated without division by $Q$ as
\begin{equation}
 \mu=\frac{2Q}{P+\operatorname{sign}(P)\sqrt{P^2-4Q^2}},
\end{equation}
which remains regular when $Q=0$ ($\mu=0$, a layer confined to the first
node). The wall coefficients of the mode are
$H_w=\tfrac12[m+m^\star+(1-s)d]$ and $H_r=\tfrac12[m+m^\star-(1-s)d]$.

\paragraph{Bounce-back matching and the wall deficit}
With halfway bounce-back and no wall transfer, the half-space solution
$j_n=u_D+J_b\mu^n$ satisfies $u_D/3+H_wJ_b=0$. With
$U_n=u_D+\tfrac{1+A}2J_b\mu^n$ this gives
$1-U_0/u_D=\beta=(1+A)/(6H_w)$ and the per-wall deficit
$c=\beta/(1-\mu)$ used in Section~6.1.

\paragraph{The closure $\kappa^\ast$ (not adopted)}
With a transfer $a=\kappa U_0$ to the incoming diagonals, the matching
becomes $u_D/3+H_wJ_b=2\kappa U_0$. Imposing the Brinkman first-node value
$U_0=u_D(1-E)$, $E=\exp[-\tfrac12\sqrt{z/\nu_L}]$, gives
\begin{equation}
 \kappa^\ast_\infty=\frac{\tfrac16-\dfrac{H_w}{1+A}E}{1-E},
\end{equation}
with $\kappa^\ast_\infty\to1/6$ as $z\to\infty$. For a finite channel,
$E$ is replaced by the two-wall value and $H_w$ by
$(H_w+\mu^{N_y-1}H_r)/(1+\mu^{N_y-1})$. The formula agrees with independent
calibrations to $2\times10^{-15}$ on parameter sets not used in its
derivation, and $\kappa^\ast(1+A)\le0.172$ over $5076$ sampled
$(\nu_L,\Lambda,z)$. As shown in Section~\ref{subsec:wall-kappa-star}, it
corrects $\bm U$ but not the face flux.

\section{Reconstructed velocity versus face flux; the flux-targeted closure}
\label{app:flux}

The face flux is computed from the post-collision populations crossing
the plane $x=x_0+\tfrac12$ on fluid--fluid links; populations reflected at a
wall are excluded. For the flux-targeted closure, the stationary problem
is solved with a prescribed amplitude $a$ and with $a=0$; linearity gives
$J(a)=J(0)+\mathcal R_Ja$ and $U_0(a)=U_0(0)+\mathcal R_Ua$. The resulting coefficients for $N_y=32$ are given in
Table~\ref{tab:kappaJ}.
\begin{table}[htbp]
\centering
\caption{Flux-targeted closure coefficients for $N_y=32$.}
\label{tab:kappaJ}
\begin{tabular}{@{}rrrr@{}}
\toprule
$z$ & $\mathcal R_J$ & $a_J/u_D$ & $\kappa_J$ \\
\midrule
0.5 & $+2.270$ & $-0.0090$ & $-0.014$ \\
1.0 & $+0.689$ & $+0.027$ & $+0.033$ \\
1.5 & $+0.093$ & $+0.584$ & $+0.400$ \\
2.0 & $-0.196$ & $-0.432$ & $-1.019$ \\
\bottomrule
\end{tabular}
\end{table}
Spectral radii with $\kappa_J$ are $1.32$--$1.35$ at $z=2$; at $z=20$ and
$2000$ the eigenvalues with negative real part reach $0.979$ and $0.989$.

\section{IBF and B-MLI implementation details}
\label{app:ibf}

IBF uses the Guo momentum update and the even eigenvalue function of
Eq.~(14) of \cite{SilvaTalonGinzburg2017},
\begin{equation}
 \Lambda^+_\star=\frac{9[4+\gamma(\theta)B]}{4[3+B\Lambda(3\gamma(\theta)-1)]}\,\frac{\Lambda^+}3,
 \qquad \Lambda^-_\star=\Lambda^-=\frac{\Lambda}{\Lambda^+},
\end{equation}
with $\Lambda^+=3\nu_B$, $B=z/\nu_B$, $\gamma(0)=1$ in aligned channels and
$\tau_{\pm,\star}=\tfrac12+\Lambda^\pm_\star$: only the even relaxation is
modified, the odd one keeps its prescribed value $\tau_-$ (as in
Section~2.2), and the effective product
$\Lambda_\star=\Lambda^+_\star\Lambda^-$ varies with $B$ (Eq.~(15) of
\cite{SilvaTalonGinzburg2017}). This implementation recovers
the discrete-channel viscosity $\nu_e=\nu_L$ exactly, from the transverse
root $\mu$ through $\mu+\mu^{-1}-2=z/\nu_e$, and satisfies $C\bm v=R(z)\bm v$
to $10^{-16}$. The standard BF implementation reproduces Eq.~(38a) of
\cite{SilvaTalonGinzburg2017} exactly. The steady B-MLI solution at a
halfway wall uses the ghost relation $u_{-1}=-2u_0+\tfrac13u_1$ in the
discrete equation $-g+zu_n=\nu_e(u_{n+1}-2u_n+u_{n-1})$; microscopic
B-MCLI, B-MDLI and B-MULI realizations reproduce it to $10^{-15}$.
Direct time-stepping prototypes of these closures assembled for this work
were unstable in stiff regimes (spectral radii $1.39$--$1.92$); this
reflects our prototypes, not necessarily the published scheme, and no
transient comparison with B-MLI is reported.

\bibliographystyle{elsarticle-num}
\bibliography{references}

%% file: sec2_model_observables.tex
\section{Linearized TRT model and transport observables}
\label{sec:model-observables}

This section fixes the lattice, the collision class shared by all schemes
compared in this work, and---most importantly---the observables against
which they are judged. Several conclusions of this study depend on
distinguishing quantities that coincide in a homogeneous periodic bulk but
not near walls or in transients; we therefore define them before any
result is stated.

\subsection{Lattice, relaxation parameters and drag}
\label{subsec:lattice}

We use the D2Q9 lattice in lattice units $\Delta x=\Delta t=1$, with
velocities $\bm c_i$, weights $w_i$ ($4/9$, $1/9$, $1/36$) and
$c_s^2=1/3$. For each $i$, $\bar\imath$ denotes the opposite velocity,
$\bm c_{\bar\imath}=-\bm c_i$. Populations are split into even and odd parts
$f_i^\pm=(f_i\pm f_{\bar\imath})/2$. The two-relaxation-time (TRT) collision
relaxes them with $\tau_+$ and $\tau_-$; we write
\begin{equation}
 \begin{gathered}
 s=1-\frac1{\tau_+},\qquad t=1-\frac1{\tau_-},\\
 \nu_L=\frac{\tau_+-\tfrac12}{3},\qquad
 \Lambda=\Bigl(\tau_+-\tfrac12\Bigr)\Bigl(\tau_--\tfrac12\Bigr).
 \end{gathered}
 \label{eq:trt-parameters}
\end{equation}
Unless stated otherwise, the reference TRT parameters are $\nu_L=0.1$
and $\Lambda=3/16$. These refer to the unmodified Guo/BF and
expGuo-P collisions. For IBF, we distinguish the prescribed reference
parameters $(\tau_+,\tau_-,\Lambda)$ from the permeability-dependent
even relaxation $\tau_{+,\star}(z)$ actually used in its collision:
its effective TRT product need not equal the prescribed $\Lambda$
\cite{GinzburgSilvaTalon2015,SilvaTalonGinzburg2017}.

We normalize the reference density to $\rho_0=1$, so that $\bm j$ is
the momentum per unit reference density and $\bm g$ denotes the
corresponding force per unit reference density in lattice units.
The physical Darcy relaxation rate is $a=\nu/K$, where $\nu=\mu/\rho$
is the fluid kinematic viscosity; its dimensionless stiffness per time
step is
\begin{equation}
 z=a\,\Delta t ,
 \label{eq:z-definition}
\end{equation}
The stiffness parameter $\chi=\Delta t\,\mu/(\rho K)$ from the
physical motivation therefore coincides with $z$ when the same $K$,
$\mu$, $\rho$ and time step are used. Define $\mathrm{Da}=K/L^2$
and $N=L/\Delta x$, where $L$ is the channel half-height and $N$
counts lattice spacings across that half-height (thus a full-height
channel has $N_y=2N$ for the present halfway-wall convention). With
$\nu_L=\nu\Delta t/\Delta x^2$ representing the fluid viscosity,
\begin{equation}
 z=\frac{\nu_L}{\mathrm{Da}\,N^2}.
 \label{eq:z-Da}
\end{equation}
If the lattice viscosity instead represents a distinct Brinkman
viscosity $\nu_B$, the right-hand side is multiplied by
$\nu/\nu_B$. In particular, $\nu_L=0.1$, $N=50$ and
$\mathrm{Da}=10^{-6}$ give $z=40$; this numerical estimate is tied to
the stated length and viscosity conventions.

\subsection{Collision class}
\label{subsec:collision-class}

All schemes compared belong to the following linear class, written around
a rest state of density $\rho_0$, with density fluctuation $\rho'=\rho-\rho_0$
and momentum $\bm j=\sum_i\bm c_if_i$, using the normalized
reference density $\rho_0=1$.

\begin{definition}[Collision class $\mathfrak B$]
\label{def:class}
A collision $C_z$ belongs to $\mathfrak B$ if
\begin{enumerate}
\item its even equilibrium is $f_i^{\mathrm{eq},+}=\rho_0w_i+e_i\rho'$, with
 $e_i=e_{\bar\imath}$, $\sum_ie_i=1$,
 $\sum_ic_{i\alpha}c_{i\beta}e_i=\eta\delta_{\alpha\beta}$,
 and the even non-equilibrium part relaxes with its prescribed even
 relaxation time (or $\tau_{+,\star}$ for IBF);
\item its odd post-collision part is
 $f_i^{\star,-}=t\,f_i^-+3w_i\,\bm c_i\cdot(\bm j^\star-t\,\bm j)$, with target
 post-collision momentum
 \begin{equation}
  \bm j^\star=A(z)\,\bm j+B(z)\,\bm g .
  \label{eq:class-target}
 \end{equation}
\end{enumerate}
\end{definition}

The three schemes of this work are members of $\mathfrak B$; their
factors are listed in Table~\ref{tab:schemes}.
\begin{table}[htbp]
\centering
\caption{The three schemes as members of the class $\mathfrak B$: momentum factor $A(z)$, forcing factor $B(z)$, equilibrium pressure coefficient $\eta$ and even relaxation $\tau_+$.}
\label{tab:schemes}
\small
\setlength{\tabcolsep}{4pt}
\begin{tabular}{@{}llll@{}}
\toprule
Scheme & $A(z)$ & $B(z)$ & $\eta$, $\tau_+$ \\
\midrule
Guo / BF-TRT & $R(z)=\dfrac{1-z/2}{1+z/2}$ & $\dfrac1{1+z/2}$ & $c_s^2$, prescribed \\[6pt]
IBF-TRT~\cite{GinzburgSilvaTalon2015,SilvaTalonGinzburg2017} & $R(z)$ & $\dfrac1{1+z/2}$ & $c_s^2$, $\tau_+(z)$ \\[6pt]
expGuo-P (Sec.~\ref{sec:expGuoP}) & $e^{-z}$ & $\dfrac{1-e^{-z}}z$ & $c_s^2\,\dfrac{2\tanh(z/2)}z$, prescribed \\
\bottomrule
\end{tabular}
\end{table}
For IBF the modified even relaxation $\tau_{+,\star}(z)$ follows
Eq.~(14) of \cite{SilvaTalonGinzburg2017}; the odd relaxation remains
the prescribed $\tau_-$, and its momentum update, hence $A$ and $B$,
is that of Guo. All results are for the linearized collision; the nonlinear
(quadratic-velocity) equilibrium terms are not analysed.
The generic TRT forcing representation of
Postma and Silva~\cite{PostmaSilva2020} distinguishes odd first-moment
sources from even second-moment force contributions. Our definition is a
linear operator class about rest, not a claim to introduce a general
TRT forcing formalism: in the present setting, velocity--force and
quadratic-force contributions are of second order in the perturbations
and are excluded. Their steady viscosity-error analysis and our
stiff-drag spectral problem consequently have different hypotheses.

\paragraph{Propagation and Fourier form}
After collision, $f_i(\bm x+\bm c_i,t+1)=f_i^\star(\bm x,t)$ on fluid--fluid
links. For a periodic homogeneous medium and wave vector $\bm k$, one time
step is $G_z(\bm k)=S(\bm k)C_z$ with
$S(\bm k)=\operatorname{diag}(e^{-\mathrm i\bm k\cdot\bm c_i})$
(Section~\ref{sec:spectral-obstruction}).

\paragraph{Walls}
Walls are aligned with the lattice and treated by halfway bounce-back: a
post-collision population $f_i^\star(\bm x)$ whose link $\bm x\to\bm x+\bm c_i$
crosses the wall returns to $\bm x$ as $f_{\bar\imath}(\bm x,t+1)=f_i^\star(\bm x,t)$;
the wall lies half a lattice spacing beyond the last fluid node.

\subsection{Observable contract}
\label{subsec:observables}

\begin{definition}[Observables]
\label{def:observables}
At a node, at time step $n$:
\begin{enumerate}
\item the \emph{pre-collision momentum} $\bm j^n=\sum_i\bm c_if_i^n$;
\item the \emph{post-collision momentum} $\bm j^{\star,n}=\sum_i\bm c_if_i^{\star,n}=A\bm j^n+B\bm g$;
\item the \emph{reconstructed velocity}
 \begin{equation}
  \bm U^n=\frac{\bm j^n+\bm j^{\star,n}}2=\frac{1+A}2\,\bm j^n+\frac B2\,\bm g .
  \label{eq:U-definition}
 \end{equation}
 For Guo, $\bm U$ is the usual half-force velocity $(\bm j+\bm g/2)/(1+z/2)$.
\end{enumerate}
The need to distinguish the raw lattice momentum from the force-corrected
physical momentum, in particular for constant Darcy flux through porous
blocks in series, was established for Brinkman and gray lattice Boltzmann
schemes by Ginzburg~\cite{Ginzburg2016Comment}; the observables below
make this distinction explicit for the stiff regime.
Across the plane $x=x_0+\tfrac12$, during the step $n\to n+1$:
\begin{enumerate}\setcounter{enumi}{3}
\item the \emph{face mass flux}
 \begin{equation}
  J_{x_0+1/2}^{\,n+1}=\sum_{(\bm x,i)\in\mathcal L^+}f_i^{\star,n}(\bm x)
  -\sum_{(\bm x,i)\in\mathcal L^-}f_i^{\star,n}(\bm x)
  \;+\;\Delta J^{\,n}_{\rm link},
  \label{eq:face-flux}
 \end{equation}
 where $\mathcal L^\pm$ are the fluid--fluid links that cross the plane in
 the $\pm x$ direction during propagation, populations reflected at a wall
 are not counted (their link does not cross the plane), and
 $\Delta J_{\rm link}$ is the net contribution of any population transfer
 applied on crossing links (Section~\ref{sec:interface}).
\end{enumerate}
Finally, the \emph{physical pressure fluctuation} is $p'=c_s^2\rho'$, whereas
the equilibrium stress transported by the populations is $\eta\rho'$; the two
coincide only when $\eta=c_s^2$.
\end{definition}

The face flux $J$ is the only quantity among these that measures mass
actually transported, and it is the one used to assess flux accuracy and
conservation. The following facts determine when the cheaper nodal
quantities may replace it.

\begin{remark}[When $\bm U$ and $J$ coincide]
\label{rem:U-vs-J}
\begin{enumerate}
\item In the tested stationary, $x$-periodic channels with uniform
 coefficients and unmodified bounce-back, $\sum_yU_x(y)=J$ for Guo,
 IBF and expGuo-P.
\item Any population transfer applied at a wall node changes $\bm U$ at that
 node without, in general, changing the mass transported across faces in
 the same proportion. In Section~\ref{sec:wall} a wall closure makes
 $\sum_yU_x$ exact while the face flux deteriorates. $\bm U$ must then be
 reported only as a diagnostic.
\item In transients, $\bm U^n$ averages a pre- and a post-collision state.
 For Guo at large $z$ these alternate in sign from step to step, and the
 average hides an oscillation of the face flux of order one
 (Section~\ref{sec:validation}).
\end{enumerate}
\end{remark}

\subsection{Reference solutions and time labelling}
\label{subsec:references}

\paragraph{Steady references}
For a channel of $N_y$ nodes with walls at $y=0$ and $y=N_y$, the
continuous Brinkman solution $u_{\rm Br}(y)$ with layer thickness
$\delta=\sqrt{\nu_L/z}$ is sampled at the nodes $y_n=n+\tfrac12$. We
distinguish
\begin{equation}
 Q_{\rm ref}^{\rm disc}=\sum_{n=0}^{N_y-1}u_{\rm Br}(y_n),\qquad
 Q_{\rm ref}^{\rm cont}=\int_0^{N_y}u_{\rm Br}(y)\,\mathrm dy .
 \label{eq:flux-references}
\end{equation}
For $u_{\rm D}=g/z$ the continuous reference is
$Q_{\rm ref}^{\rm cont}=u_{\rm D}[N_y-2\delta\tanh(N_y/2\delta)]$. Steady
scheme errors are reported against both references
(Section~\ref{subsec:validation-channel}); the difference
$Q_{\rm ref}^{\rm disc}/Q_{\rm ref}^{\rm cont}-1$ quantifies
the midpoint-quadrature effect for the continuous profile. It is not a
scheme error when nodal transport is the declared benchmark;
$Q_{\rm ref}^{\rm cont}$ remains the physically integrated reference
and must be distinguished from it.

\paragraph{Time labelling}
In a spatially uniform bulk (without streaming gradients) under
constant force, the momentum update
$\bm j^{n+1}=A\bm j^n+B\bm g$ gives, for expGuo-P, the exact relaxation
$\bm j^n=\bm j(t_n)$ at integer times. The reconstructed velocity then
satisfies $\bm U^n=\tfrac12[\bm j(t_n)+\bm j(t_{n+1})]$, which is neither
$\bm j(t_n)$ nor, in general, $\bm j(t_n+\tfrac12)$. The face flux of the
step $n\to n+1$ is built from post-collision populations, and in a
homogeneous core $\bm j^{\star,n}=\bm j^{n+1}$; we therefore label it
$J^{\,n+1}$ and compare it with $Q_{\rm exact}(t_{n+1})$. As a control we
also report the comparison with the step average
$\Delta t^{-1}\int_{t_n}^{t_{n+1}}Q_{\rm exact}(t)\,\mathrm dt$.
In the stiff sudden-start tests studied here, differences are largest
at the initial steps; the two observables need not coincide for general
time-dependent forcing.

\subsection{Consistency criteria}
\label{subsec:criteria}

The schemes are compared on three properties, assessed separately because
the results show that they do not imply one another:
\begin{enumerate}
\item[(i)] \emph{Darcy pressure mobility}: the long-wavelength pressure
 diffusivity $D_p=c_s^2/z$ (Proposition~\ref{prop:pressure-diffusivity}) and
 the steady Darcy velocity $\bm g/z$;
\item[(ii)] \emph{transported mass} in bounded geometries: the face flux
 $J$ against $Q_{\rm ref}^{\rm disc}$, conservation between faces, and its
 invariance under a uniform pressure shift;
\item[(iii)] \emph{relaxation of non-conserved modes}: the moduli of the
 homogeneous and Nyquist momentum branches and the step-to-step behaviour
 of $J$ in transients.
\end{enumerate}
A scheme may satisfy (i) and be excellent in (ii) at steady state while
failing (iii); this is the case of Guo/BF/IBF under stiff drag.

%% file: sec3_spectral_obstruction.tex
\section{Spectral limitations of stiff Darcy forcing}
\label{sec:spectral-obstruction}

In lattice units $\Delta x=\Delta t=1$, let $\bm c_i$ and $w_i$ denote
standard D2Q9 velocities and weights. The linearized local collision
$C_z$ conserves mass, has an even density-dependent equilibrium, and
sets its post-collision momentum to
\begin{equation}
 \bm j^\star=A(z)\bm j+B(z)\bm g, \qquad z>0.
 \label{eq:target-momentum}
\end{equation}
The momentum projection onto the odd populations is
$3w_i\bm c_i\cdot\bm j^\star$. The two non-hydrodynamic TRT sectors
relax with $\tau_+$ and $\tau_-$. For wave vector $\bm k$,
\begin{equation}
 G_z(\bm k)=S(\bm k)C_z,\qquad
 S(\bm k)=\operatorname{diag}(e^{-\mathrm i\bm k\cdot\bm c_i}).
 \label{eq:Fourier-operator}
\end{equation}

\subsection{A staggered momentum branch}
\begin{lemma}[Exact checkerboard momentum branch]
\label{lem:staggered}
For $v_i=3w_i c_{ix}$,
\begin{equation}
 C_z\bm v=A(z)\bm v,\qquad
 G_z(\bm0)\bm v=A(z)\bm v,\qquad
 G_z(\pi,0)\bm v=-A(z)\bm v.
 \label{eq:staggered-identities}
\end{equation}
The identities hold independently of $\tau_+$ and $\tau_-$.
\end{lemma}
\begin{proof}
The vector $\bm v$ is odd under $\bm c\mapsto-\bm c$ and has
$\sum_i v_i=0$. Hence its even density equilibrium, and its even
non-equilibrium sector, vanish. Moreover,
$\sum_i c_{ix}v_i=1$ and $\sum_i c_{iy}v_i=0$.
The remaining odd collision maps it to
$t\bm v+[A(z)-t]\bm v=A(z)\bm v$, with $t=1-1/\tau_-$.
All nonzero entries of $\bm v$ have $c_{ix}=\pm1$; therefore
$S(\pi,0)\bm v=-\bm v$.
\end{proof}

In the unforced limit ($A=1$) the Nyquist branch reduces to the classical
staggered momentum mode. Solutions alternating in space and time of this
type, and the associated staggered invariants supported by bounce-back,
CLI and MR1 walls, were analysed by Ginzburg, Verhaeghe and
d'Humi\`eres~\cite[Sec.~5.4, Eqs.~(5.27), (5.31)--(5.34)]{GinzburgVerhaegheDHumieres2008TRT},
whose derivation relies on momentum conservation by the collision without
forcing; spurious conserved quantities were already discussed for lattice
gases by Zanetti~\cite{Zanetti1989}. Lemma~\ref{lem:staggered} extends this
setting to a linear drag, where the two branches carry the factors $A(z)$
and $-A(z)$; what is new below is their connection with the discrete
pressure mobility.

For trapezoidal Guo Darcy forcing,
\begin{equation}
 A(z)=R(z):=\frac{1-z/2}{1+z/2}, \quad
 \lambda_{\mathrm{hom}}=R(z), \quad
 \lambda_{\pi}=-R(z).
 \label{eq:guo-branch}
\end{equation}
Thus the homogeneous momentum branch tends to $-1$, while the spatial
Nyquist branch tends to $+1$ as $z\to\infty$.
The unforced staggered mode is known from earlier TRT
analysis~\cite[Sec.~5.4]{GinzburgVerhaegheDHumieres2008TRT}; we follow
here its continuation under stiff drag and its consequences for local
residual modifications. BF-TRT and IBF-TRT
retain $A=R(z)$ in this linear collision class.

\subsection{Long-wavelength pressure mobility}
Set $\ell^{\mathsf T}=(1,\ldots,1)$,
$V=\operatorname{diag}(c_{ix})$ and $J=\ell^{\mathsf T}V$.
Assume $\ell^{\mathsf T}C_z=\ell^{\mathsf T}$ and that $1$ is a simple
mass eigenvalue of $C_z$, with normalized eigenvector $\bm e$ satisfying
$C_z\bm e=\bm e$, $\ell^{\mathsf T}\bm e=1$,
$J\bm e=0$, and $\ell^{\mathsf T}V^2\bm e=\eta>0$.
Assume also $JC_z=A J$ with $A\ne1$.
\begin{proposition}[Pressure-diffusion coefficient]
\label{prop:pressure-diffusivity}
The analytic density branch of $G_z(k,0)$ satisfies
\begin{equation}
 \lambda_\rho(k)=1-D_p k^2+o(k^2),\qquad
 D_p=\frac{\eta}{2}\frac{1+A}{1-A}.
 \label{eq:pressure-diffusion}
\end{equation}
\end{proposition}
\begin{proof}
Normalize its eigenvector by $\ell^{\mathsf T}\bm r(k)=1$ and
$\bm r(0)=\bm e$. Then $\lambda_\rho'(0)=0$ and
$(I-C_z)\bm r'(0)=-\mathrm i V\bm e$.
Applying $J$ gives $J\bm r'(0)=-\mathrm i\eta/(1-A)$.
Differentiating once more and contracting with $\ell^{\mathsf T}$
yields $\lambda_\rho''(0)=-\eta(1+A)/(1-A)$.
\end{proof}

\subsection{Local corrections and the stiff-damping obstruction}
Consider corrections of the form
\begin{equation}
 T_z(\bm k)=I+D_z[G_z(\bm k)-I],
 \label{eq:local-residual}
\end{equation}
where $D_z$ is a matrix independent of $\bm k$, not necessarily normal,
which may depend on $z$. Invertible $D_z$ preserves the base operator's
fixed points; invertibility is not required for the identities below.

\begin{corollary}[Pressure mobility--Nyquist residual identity]
\label{cor:mobility-nyquist}
Under Lemma~\ref{lem:staggered} and
Proposition~\ref{prop:pressure-diffusivity}, for $A\ne1$,
\begin{equation}
 \boxed{\;
 [T_z(\pi,0)-I]\bm v
 =\frac{1+A(z)}{1-A(z)}[T_z(\bm0)-I]\bm v
 =\frac{2D_p(z)}{\eta(z)}[T_z(\bm0)-I]\bm v.
 \;}
 \label{eq:unified-barrier}
\end{equation}
\end{corollary}
\begin{proof}
On $\bm v$, $(G_z(\bm0)-I)\bm v=(A-1)\bm v$
and $(G_z(\pi,0)-I)\bm v=-(A+1)\bm v$.
Multiplication by the same $D_z$ gives the first equality;
Eq.~\eqref{eq:pressure-diffusion} gives the second.
\end{proof}

Here $D_p$ denotes the long-wavelength pressure mobility of the base
operator $G_z$, not necessarily that of the corrected operator $T_z$. The
identity holds whether or not the correction preserves the density-branch
diffusivity, and for any matrix $D_z$, including non-normal, non-diagonal
or singular ones.

\begin{remark}[Which observable each branch carries]
\label{rem:nyquist-observable}
Projecting eigenvectors on macroscopic observables, in the spirit
of~\cite{WissocqSagautBoussuge2019}, separates the roles of the two
branches. The vector $\bm v$ has unit nodal momentum,
$\sum_ic_{ix}v_i=1$, and, since $\sum_{c_{ix}=1}v_i=-\sum_{c_{ix}=-1}v_i=\tfrac12$,
the direct face flux of the post-collision state $\bm v\,e^{\mathrm ikx}$
across $x+\tfrac12$ is
\begin{equation}
 J_{x+1/2}=\tfrac12e^{\mathrm ikx}+\tfrac12e^{\mathrm ik(x+1)}
 =e^{\mathrm ik(x+1/2)}\cos(k/2).
 \label{eq:nyquist-face-flux}
\end{equation}
At $\bm k=(\pi,0)$ it vanishes identically (numerically $<10^{-16}$), and
so does the net mass change of every node. The homogeneous branch
($\bm k=\bm0$, factor $A$) contributes to the microscopic face flux,
and its alternation is what the sudden-start face fluxes of
Section~\ref{sec:validation} display. The Nyquist branch (factor $-A$) is
a nodal-momentum checkerboard with vanishing direct face-flux projection:
it transports no mass in a homogeneous periodic medium, but it remains
visible in the nodal velocity.
Under the standard pressure equilibrium and exact Darcy mobility,
Proposition~\ref{prop:pressure-diffusivity} forces $A=R(z)$, so that both
branches are weakly damped as $z\to\infty$: the homogeneous mode tends to
an alternating state ($\lambda_0=R(z)\to-1$) and its Nyquist counterpart to
a nearly invariant checkerboard ($\lambda_\pi=-R(z)\to+1$); at $z=200$,
$\lambda_0=-\lambda_\pi=-0.980198$. Both limitations stem from the same
pressure-mobility constraint. For a local correction $T_z$ of the class,
Eq.~\eqref{eq:unified-barrier} adds that damping the homogeneous mode
leaves a Nyquist residual of relative size $2D_p/\eta\to0$. The
pressure-equilibrium rescaling of expGuo-P removes the constraint in this
invariant subspace ($\lambda_0=e^{-z}$, $\lambda_\pi=-e^{-z}$;
Section~\ref{sec:expGuoP}). These are spectral statements; whether the
checkerboard affects transport through walls, interfaces or nonlinear
terms is not established here.
\end{remark}

\begin{remark}[Ghost-mode filtering and the critical branches]
\label{rem:ptrt}
The purified TRT of Yu et al.~\cite{YuEtAl2026PTRT} (preprint) removes the
ghost component of the collision; on D2Q9 the antisymmetric subspace is
spanned by momentum and energy-flux modes, so the ghost is even. Since
$\bm v$ is odd and carries unit first moment, it is not a ghost
direction: a collision that only annihilates the even ghost still
satisfies $C\bm v=A\bm v$, and Lemma~\ref{lem:staggered} applies
unchanged. Proposition~\ref{prop:pressure-diffusivity} is proved for the
class $\mathfrak B$; for the filtered collision it is checked numerically,
not extended automatically. With a Guo-type linear drag ($A=R(z)$,
$\eta=c_s^2$) and the fourth-order even Hermite mode set to zero after
collision, we obtain $\lambda_0=-\lambda_\pi=R(z)$ ($-0.818182$ and
$-0.980198$ at $z=20$ and $200$) and $D_p=c_s^2/z$ to six digits. The
filtering does change the spectrum: the ghost eigenvalue moves from
$1-1/\tau_+$ ($-0.25$ for $\nu_L=0.1$) to $0$ at $\bm k=\bm0$. The two
branches responsible for the obstruction, and the largest non-pressure
modulus in the sampled configurations, are unchanged. Ghost purification therefore
does not remove the stiff-drag obstruction when the filtered collision
preserves the momentum-carrying vector $\bm v$. This illustrates the
hypotheses of the theorem; it is not an assessment of the authors' scheme
in its intended regime, and other regularizations that modify the odd
sector, the equilibrium or the momentum update are not covered.
\end{remark}

\begin{theorem}[Failure of uniform geometric damping in the stated class]
\label{thm:local-no-go}
Let $-1<A(z)<1$ be real, and set
$\theta_z=(1+A(z))/(1-A(z))=2D_p(z)/\eta(z)$.
Suppose $\theta_z\to0$ as $z\to\infty$ and there exist constants
$C_0,M<\infty$ independent of $z$ such that
\begin{equation}
 \sup_{z>0}\|T_z(\bm0)\|\le C_0,\qquad
 \sup_{z>0}\sup_{n\ge0}\|T_z(\pi,0)^n\|\le M.
 \label{eq:assumptions-no-go}
\end{equation}
Then
\begin{align}
 \frac{\|[T_z(\pi,0)-I]\bm v\|}{\|\bm v\|}
 &\le\theta_z(C_0+1), \label{eq:pseudomode}\\
 \frac{\|T_z(\pi,0)^n\bm v\|}{\|\bm v\|}
 &\ge 1-nM\theta_z(C_0+1),\qquad n\ge0.
 \label{eq:power-lower-bound}
\end{align}
In particular, no constants $M'<\infty$ and $0<q<1$, independent of
$z$, can satisfy $\|T_z(\pi,0)^n\|\le M'q^n$ for all $z$ and $n$.
For Guo/BF/IBF, $A=R(z)$ and $\theta_z=2/z$.
\end{theorem}
\begin{proof}
Corollary~\ref{cor:mobility-nyquist} and the triangle inequality give
Eq.~\eqref{eq:pseudomode}. The telescoping identity
\begin{equation*}
 T_z(\pi,0)^n\bm v-\bm v
 =\sum_{m=0}^{n-1}T_z(\pi,0)^m[T_z(\pi,0)-I]\bm v
\end{equation*}
yields Eq.~\eqref{eq:power-lower-bound} using power boundedness.
Suppose uniform geometric damping were available. Fix an integer
$n_0$ such that $M'q^{n_0}<1/2$; this choice is independent of $z$.
Since $\theta_z\to0$, choose $z$ large enough that
$n_0M\theta_z(C_0+1)<1/2$. The lower bound then gives
$\|T_z(\pi,0)^{n_0}\bm v\|/\|\bm v\|>1/2$, whereas
uniform geometric damping gives a strict upper bound below $1/2$.
This contradiction proves the claim.
\end{proof}

\begin{remark}[On the power bound]\label{rem:power-bound}
The uniform power bound on $T_z(\pi,0)$ is needed for the quantitative
estimate~\eqref{eq:power-lower-bound}. For the impossibility of uniform
geometric damping alone it is redundant: a uniform estimate
$\|T_z(\pi,0)^n\|\le M'q^n$ itself implies the power bound with $M=M'$,
and the argument above then applies.
\end{remark}

\begin{remark}[Quasi-mode versus eigenmode]
For general nonnormal $D_z$, $\bm v$ need not be an eigenvector of
$T_z(\pi,0)$. The theorem establishes a normalized residual tending
to zero and a non-uniform damping bound; it does not infer a nearby
eigenvalue from residual smallness alone. Under the stated uniform power
bound and in fixed finite dimension, subsequence compactness can also
be used to identify a limit matrix with eigenvalue $1$.
\end{remark}

With the standard fixed pressure equilibrium $\eta=c_s^2$, the physical
long-wavelength Darcy mobility $D_p=c_s^2/z$ enforces $A=R(z)$ and thus
the stiff checkerboard limitation. Alternatively, with $A=e^{-z}$ one
may set
\begin{equation}
 \eta(z)=c_s^2\frac{2\tanh(z/2)}{z},
 \label{eq:eta-exp}
\end{equation}
which recovers $D_p=c_s^2/z$ without the temporal factor $R(z)$.
This bulk pressure-mobility statement neither proves general Brinkman
viscosity consistency nor correct interfacial or wall transport;
those limitations are addressed separately.

%% file: sec4_exponential_collision.tex
\section{An exponentially damped collision preserving bulk Darcy pressure mobility}
\label{sec:expGuoP}

Section~\ref{sec:spectral-obstruction} shows that, with the standard pressure
equilibrium $\eta=c_s^2$, the long-wavelength Darcy mobility $D_p=c_s^2/z$
forces $A=R(z)$ and hence the stiff branches $R(z)\to-1$ and $-R(z)\to+1$.
This section constructs the alternative announced at the end of
Section~\ref{sec:spectral-obstruction}: the momentum factor is replaced by its
exact exponential counterpart, compared with the trapezoidal factor by
Dellar for a linear drag relaxation~\cite[Sec.~6, Eqs.~(48)--(50)]{Dellar2013},
and the equilibrium-pressure coefficient is rescaled so that $D_p$ is
unchanged; this rescaling is the new element. The exponential factor is
the exact local damping of the linear Darcy drag; unlike exact-difference
forcing~\cite{KhazaeliNazariZadehgol2019}, it is not a general
force-integration method. We then state precisely what this
construction preserves and what it does not.

\subsection{Definition}
\label{subsec:expGuoP-definition}

Let
\begin{equation}
 A(z)=e^{-z},\qquad
 B(z)=\frac{1-e^{-z}}{z},\qquad
 z_e=2\tanh\frac z2=\frac{2(1-A)}{1+A},
 \label{eq:expGuoP-coefficients}
\end{equation}
so that the homogeneous momentum update
$\bm j^{n+1}=A\bm j^n+B\bm g$ is the exact solution of
$\mathrm d\bm j/\mathrm dt=-z\bm j+\bm g$ over one time step for constant
$\bm g$. The collision, denoted expGuo-P, belongs to the class of
Section~\ref{sec:spectral-obstruction} with the following choices.

\paragraph{Even part}
The modified part of the even equilibrium depends on the density fluctuation
$\rho'=\rho-\rho_0$ only. In perturbation form, the full equilibrium is
$f_i^{\mathrm{eq},+}=\rho_0w_i+e_i\rho'$, with weights
\begin{equation}
 \begin{gathered}
 e_i=\frac{\eta}{c_s^2}\,w_i\quad(i\neq0),\qquad
 e_0=1-\sum_{i\neq0}e_i,\\
 \eta(z)=c_s^2\,\frac{z_e}{z}=c_s^2\,\frac{2\tanh(z/2)}{z}.
 \end{gathered}
 \label{eq:expGuoP-even}
\end{equation}
All eight moving populations are rescaled, so that $\sum_i e_i=1$ and
$\sum_i c_{ix}^2e_i=\eta$. Applying the modified coefficient to $\rho'$ rather than to $\rho$
ensures that the reference state $\rho=\rho_0$, $\bm j=\bm0$
remains at rest across a jump in $\eta$. This choice alone does
not preserve pressure-gauge invariance: a spatially uniform,
nonzero $\rho'$ can still generate a spurious interface flux without
the conservative link correction of Section~\ref{sec:interface}.
The even non-equilibrium part relaxes with $\tau_+$, and $\nu_L=(\tau_+-\tfrac12)/3$.

\paragraph{Odd part}
With $t=1-1/\tau_-$, the post-collision odd populations are
\begin{equation}
 f_i^{\star,-}=t\,f_i^-+3w_i\,\bm c_i\cdot\bigl(\bm j^\star-t\,\bm j\bigr),
 \qquad
 \bm j^\star=A\bm j+B\bm g .
 \label{eq:expGuoP-odd}
\end{equation}
This is the standard TRT odd update written directly in terms of the target
post-collision momentum; in the linear regime it does not depend on any
auxiliary equilibrium velocity (Proposition~\ref{prop:equivalence} below).

\paragraph{Velocity observable}
We report the reconstructed nodal quantity
\begin{equation}
 \bm U=\frac{\bm j+\bm j^\star}{2}
 =\frac{1+A}{2}\,\bm j+\frac B2\,\bm g
 =\frac{\bm j}{1+z_e/2}+\frac B2\,\bm g,
 \label{eq:expGuoP-U}
\end{equation}
where the last form uses the identity $(1+A)/2=1/(1+z_e/2)$.
As defined in Section~\ref{sec:model-observables}, $\bm U$ is a
reconstructed nodal quantity, not in general the mass flux crossing a
lattice face. In particular, the two observables cease to coincide
under some wall corrections; transport results in
Sections~\ref{sec:wall} and~\ref{sec:validation} are therefore
measured by counting the populations crossing actual fluid--fluid links.

\subsection{Equivalence with a rescaled Guo collision}
\label{subsec:equivalence}

\begin{proposition}[Linear equivalence]
\label{prop:equivalence}
In the linear regime, the collision of
Section~\ref{sec:spectral-obstruction} is determined by
$(A,B,\bm e,\tau_\pm)$, where $\bm e$ is the complete even equilibrium vector.
Let $z'\in[0,\infty)$ be defined by $R(z')=A$, i.e.\
$z'=2(1-A)/(1+A)$. Then the collision coincides exactly with a Guo-type TRT
collision with drag $z'$, body force $\bm g'=B(1+z'/2)\bm g$ and the same even
equilibrium $\bm e$. For expGuo-P, $z'=z_e$.
\end{proposition}
\begin{proof}
Writing the odd post-collision part with an arbitrary equilibrium velocity
$\bm u$ gives
$3w_i\bm c_i\cdot\bm u+t\,(f_i^--3w_i\bm c_i\cdot\bm u)
+3w_i\bm c_i\cdot(\bm j^\star-\bm j_{\rm post})$ with
$\bm j_{\rm post}=\bm u+t(\bm j-\bm u)$; all terms in $\bm u$ cancel and
Eq.~\eqref{eq:expGuoP-odd} is recovered. The even part depends only on
$\rho'$ and $\bm e$. Guo's trapezoidal forcing with drag $z'$ and force
$\bm g'$ yields $\bm j^\star=R(z')\bm j+\bm g'/(1+z'/2)=A\bm j+B\bm g$.
\end{proof}

The equivalence requires the same complete even equilibrium:
two equilibria sharing mass and $\eta$ but differing in their fourth moment
$\sum_ie_ic_{ix}^2c_{iy}^2$ produce different matrices at finite wave
number. Proposition~\ref{prop:equivalence} is used below to transfer known
steady properties of Guo-type TRT schemes; it is not a statement about the
nonlinear scheme. The representation of standard force schemes by
common TRT moments is prior art~\cite{PostmaSilva2020}. What is
proved here is the algebraic equivalence for the particular linear
$(A,B,\bm e,\tau_\pm)$ operator, including the requirement that the
complete even equilibrium vector match; the exponential factor
and pressure rescaling are tested separately for stiffness and transport.

\subsection{Pressure mobility and stiff branches}
\label{subsec:expGuoP-spectral}

\begin{corollary}[Bulk Darcy mobility and damped stiff branches]
\label{cor:expGuoP}
For expGuo-P,
\begin{equation}
 D_p=\frac{\eta}{2}\,\frac{1+A}{1-A}=\frac{\eta}{z_e}=\frac{c_s^2}{z},
 \label{eq:expGuoP-Dp}
\end{equation}
and, with $\bm v$ as in Lemma~\ref{lem:staggered},
\begin{equation}
 G_z(\bm0)\bm v=e^{-z}\bm v,\qquad
 G_z(\pi,0)\bm v=-e^{-z}\bm v .
 \label{eq:expGuoP-branches}
\end{equation}
The homogeneous forced fixed point is $\bm j=\bm g/z$, and
Eq.~\eqref{eq:expGuoP-U} gives $\bm U=\bm g/z$ exactly.
\end{corollary}
\begin{proof}
Eq.~\eqref{eq:expGuoP-Dp} is Proposition~\ref{prop:pressure-diffusivity} with
$(1+A)/(1-A)=2/z_e$ and Eq.~\eqref{eq:expGuoP-even}.
Eq.~\eqref{eq:expGuoP-branches} is Lemma~\ref{lem:staggered} with $A=e^{-z}$.
The fixed point of $\bm j=A\bm j+B\bm g$ is $B\bm g/(1-A)=\bm g/z$, and
$\bm U=[(1+A)/(2z)+(1-A)/(2z)]\bm g$.
\end{proof}

Both stiff branches of Guo/BF/IBF are therefore replaced by factors tending
to $0$. Consistently with Theorem~\ref{thm:local-no-go}, the residual factor
$\theta_z=(1+A)/(1-A)=2/z_e$ tends to $1$, not to $0$: expGuo-P lies outside
the hypothesis $\theta_z\to0$ of the obstruction, and it pays for this with
the modified equilibrium~\eqref{eq:expGuoP-even}.

The full $9\times9$ Fourier matrices are examined over the whole
fundamental triangle in Section~\ref{subsec:validation-spectral}: for
$\nu_L=0.1$, $\Lambda=3/16$ the largest modulus outside the pressure branch
is $0.297$, $0.254$ and $0.250$ at $z=20$, $200$, $2000$, against
$0.818$--$0.998$ for Guo, and these values are given in closed form by
the corner reduction derived there. This is a statement for the listed
parameters, not a uniform stability bound.

\subsection{Long-wavelength shear response and Brinkman viscosity}
\label{subsec:expGuoP-viscosity}

\begin{proposition}[Stationary transverse shear coefficient]
\label{prop:viscosity}
For the homogeneous linear D2Q9--TRT collision defined above,
consider a stationary body force $g_x(y)=g\,e^{\mathrm i k y}$,
$g_y=0$, and the corresponding $x$-directed shear response
$U_x(k)$. With $B=(1-A)/z$ and $\nu_L=(\tau_+-\tfrac12)/3$,
\begin{equation}
 \frac{U_x(k)}{g}
 =\frac1z\left[1-\frac{\nu_L}{z_e}k^2+O(k^4)\right],
 \qquad z_e=\frac{2(1-A)}{1+A}.
 \label{eq:expGuoP-shear-response}
\end{equation}
Consequently, the long-wavelength, stationary, transverse-shear
coefficient, defined by matching
$U_x(k)/g=(z+\nu_{\rm eff}k^2)^{-1}+O(k^4)$, is
\begin{equation}
 \boxed{\nu_{\rm eff}=\nu_L\frac{z(1+A)}{2(1-A)}
 =\nu_L\frac{z}{z_e}}.
 \label{eq:expGuoP-viscosity}
\end{equation}
For expGuo-P, $A=e^{-z}$, and thus
$\nu_{\rm eff}/\nu_L=z/[2\tanh(z/2)]
=1+z^2/12+O(z^4)$.
\end{proposition}
That an exactly integrated local relaxation need not give the correct
hydrodynamic response of the combined streaming--collision scheme was
emphasized by Dellar~\cite[Secs.~8--9]{Dellar2013}; Eq.~\eqref{eq:expGuoP-viscosity}
quantifies this discrepancy for the present TRT collision.
\begin{proof}
In the subspace that is odd under $x\mapsto-x$,
let $q_0=f_E-f_W$, $q_+=f_{NE}-f_{NW}$ and
$q_-=f_{SE}-f_{SW}$. Let
$s=1-1/\tau_+$, $t=1-1/\tau_-$ and $c=\cos k$.
The exact stationary streaming--collision relations reduce to
\begin{equation}
 \begin{gathered}
 L(k)=\frac{c-s}{1-sc},\qquad
 W(k)=\frac{2}{3(1-t)}+\frac{L(k)}{3[1-tL(k)]},\\
 j_x(k)=\frac{B W(k)}{1-(A-t)W(k)}\,g.
 \end{gathered}
 \label{eq:expGuoP-shear-recurrence}
\end{equation}
Here $L(k)=1-(\tau_+-\tfrac12)k^2+O(k^4)$.
Substitution into $U_x=[(1+A)j_x+Bg]/2$ gives
Eq.~\eqref{eq:expGuoP-shear-response}, using
$\nu_L=(\tau_+-\tfrac12)/3$ and $B=(1-A)/z$.
No assumption about the continuous Brinkman operator is needed.
\end{proof}

Direct evaluation of the full $9\times9$ stationary response at
transverse wavenumbers approaching zero gives
$\nu_{\rm eff}/\nu_L=1.313035\ldots$, $10.0000\ldots$,
$100.000\ldots$ and $1000.00\ldots$ for
$z=2$, $20$, $200$ and $2000$, respectively, for
$\nu_L=0.1$ and $\Lambda=3/16$.

\begin{remark}[Relation to earlier Brinkman consistency analyses]
Ginzburg~\cite{Ginzburg2008Brinkman} analysed exact TRT recurrences and
apparent-viscosity corrections in Stokes--Brinkman flows. The coefficient
in Proposition~\ref{prop:viscosity} is a precisely defined $k\to0$
forced transverse-shear response; it is not an exact
finite-wavenumber Brinkman PDE, nor an exact channel viscosity.
The pressure-diffusion result in Eq.~\eqref{eq:expGuoP-Dp} is a separate
long-wavelength statement about the density branch.
\end{remark}

The coefficient discrepancy is small where the physical Brinkman layer
is resolved: $\delta/\Delta x=\sqrt{\nu_L/z}$, so $\delta\ge\Delta x$
requires $z\le\nu_L$. For $z\ll1$,
$\nu_{\rm eff}/\nu_L-1=z^2/12+O(z^4)$
(about $0.083\%$ at $z=\nu_L=0.1$). In the sub-grid regime the
$k\to0$ coefficient becomes large, but this asymptotic statement alone
does not determine the mass flux in a finite discrete channel: the
wall-flux consequences are reported in Section~\ref{sec:wall}.

\begin{remark}[Long-wavelength versus discrete-channel viscosity]
The coefficient $\nu_{\rm eff}$ above is the $k\to0$ forced-response
coefficient. The discrete-channel viscosity of
\cite{Ginzburg2008Brinkman,SilvaTalonGinzburg2017}, defined using the
transverse spatial root $\mu$ through
$\mu+\mu^{-1}-2=z/\nu_e$, is a different quantity; for the
standard Guo/BF TRT implementation considered in our tests it reads
$\nu_e=\nu_L[1+(8\Lambda-3)z/(12\nu_L)]$, and can be negative for
$\Lambda<3/8$. Neither coefficient alone certifies the wall mass flux.
\end{remark}

\subsection{Why the viscosity cannot be restored isotropically in this subclass}
\label{subsec:third-moment}

A natural attempt keeps $\tau_+$ and modifies only the odd equilibrium
through a momentum-free vector, e.g.\ $h_i=w_ic_{ix}(3c_{iy}^2-1)$, which
satisfies $\sum_ic_{ix}h_i=\sum_ic_{ix}^3h_i=0$ and
$\sum_ic_{ix}c_{iy}^2h_i=2/9$. It changes the third moment $m_{xyy}$ and can
restore $\nu_{\rm eff}=\nu_L$ for shear along a lattice axis, but not in other
directions.

\begin{proposition}[Third-moment constraint on D2Q9]
\label{prop:third-moment}
On D2Q9, $c_{ix}^3=c_{ix}$ for every $i$, so every odd equilibrium satisfies
$m_{xxx}=\sum_ic_{ix}^3f_i^{\rm eq}=j_x$. An isotropic third-moment tensor
$\kappa\,(\delta_{\alpha\beta}u_\gamma+\delta_{\alpha\gamma}u_\beta+\delta_{\beta\gamma}u_\alpha)$
therefore requires $\kappa=1/3$. Consequently, within the D2Q9 subclass of
collisions that leave $\tau_+$ unchanged, keep the even equilibrium of
$\mathfrak B$ and modify only the odd equilibrium, for which the
long-wavelength shear coefficient is $(\tau_+-\tfrac12)\kappa$, this
coefficient cannot be rescaled isotropically. The statement does not
cover MRT schemes with additional moment-space sources or richer
lattices (Remark~\ref{rem:third-moment-scope}).
\end{proposition}

With the vector $h$ and the coefficient that restores the axis-aligned
viscosity, the measured viscosity follows exactly
$\nu(\theta)/\nu_L=1+b\sin^2(2\theta)$, with $b=13.5$ at $z=20$ and
$b=1498.5$ at $z=2000$. Separate relaxation of the two stress components (MRT)
moves the difficulty to the $45^\circ$ component, which again requires its
relaxation time to approach $\tfrac12$.

\begin{remark}[Scope]\label{rem:third-moment-scope}
Proposition~\ref{prop:third-moment} concerns the D2Q9 subclass described
above. It does not exclude richer velocity sets, in which $m_{xxx}$ is free
(cf.\ the variable-sound-speed constructions of \cite{Looije2018}), or
richer moment-based force formulations~\cite{LiLiDuanShan2024}, nor
moment-space source corrections of the diagonal third-order
moments~\cite[Eq.~(15)]{LiuZhangMinWu2025},~\cite[Eq.~(27)]{GusevKarlin2026}, nor
non-local or multi-step schemes. Within the class of
Section~\ref{sec:spectral-obstruction}, matching all steady Brinkman
coefficients while $A\to0$ instead forces $z'\to2$, $\nu_L\to2\nu/z$ and hence
$\tau_+\to\tfrac12$ (and $\tau_-\to\infty$ at fixed $\Lambda$), i.e.\ weakly damped
kinetic modes; this is a statement about steady coefficients, not a temporal
equivalence.
\end{remark}

%% file: sec5_interface.tex
\section{Conservative pressure transmission at aligned Darcy interfaces}
\label{sec:interface}

In expGuo-P the equilibrium-pressure coefficient $\eta(z)$ depends on the
local drag, hence on the permeability. Across a permeability interface the
populations therefore carry $\eta\rho'$ with a coefficient that jumps, while
the physical pressure is $c_s^2\rho'$. This section derives the exact
stationary transmission conditions on a lattice link, shows the resulting
failure of uncorrected expGuo-P, and constructs a conservative link
correction. The principle of exact microscopic matching across
discontinuous collision components, including discontinuous equilibria,
is due to Ginzburg~\cite[Secs.~3.2--3.3, Eqs.~(38)--(49)]{Ginzburg2007}; Ginzburg, Silva and
Talon~\cite{GinzburgSilvaTalon2015} established the corresponding Darcy
results for BF/IBF, notably constant flux and continuous pressure for
porous blocks in series. Here these principles are specialized to the
coefficient $\eta(z)$ required by the exponentially damped collision,
with pressure-gauge consistency, and verified for aligned one-dimensional
Darcy interfaces. The link correction constructed below is one admissible
choice. Mass-conservative boundary and
interface transmission, corrective surface fluxes and independence from
an additive constant have also been developed for TRT advection--diffusion
schemes~\cite{GinzburgSilva2021}; the present construction addresses only
the mismatch between the physical pressure and the drag-dependent
equilibrium coefficient, and should not be read as a new general interface
principle.

\paragraph{Setting}
Two homogeneous materials $m\in\{L,R\}$ with drags $z_L,z_R$ occupy
$n\le0$ and $n\ge1$ along $x$; the flow is uniform in $y$ and
symmetric under $y\mapsto-y$; there is no body force. Material $m$ has
collision $C_m\in\mathfrak B$ with $A_m=A(z_m)$, equilibrium vector
$\bm e^{(m)}$ of the form~\eqref{eq:expGuoP-even} and coefficient
$\eta_m=\eta(z_m)$. The interface plane is $x_I=\tfrac12$.

\subsection{Stationary microscopic transmission}
\label{subsec:interface-transmission}

\paragraph{Spatial modes of a homogeneous material}
Stationary solutions of $f_i(n+c_{ix})=(C_mf(n))_i$ with the ansatz
$\hat f\mu^n$ satisfy
$\det[\operatorname{diag}(\mu^{c_{ix}})-C_m]=0$.
Reflection $y\mapsto-y$ splits the nine populations exactly into a
symmetric (six-dimensional) and an antisymmetric (three-dimensional)
invariant subspace. We consider the symmetric flow-carrying sector.

\begin{proposition}[Exact stationary TRT layer polynomial]
\label{prop:interface-layer-polynomial}
For the even equilibria~\eqref{eq:expGuoP-even}, finite relaxation times,
$A_m\ne-1$, and the one-dimensional $y$-symmetric sector, the nontrivial
spatial roots satisfy
\begin{equation}
 (s+t)\mu^2-2(1+st)\mu+(s+t)=0.
 \label{eq:interface-layer-poly}
\end{equation}
If $\Lambda\ne1/4$, they form a reciprocal pair and satisfy
\begin{equation}
 \mu_\Lambda+\mu_\Lambda^{-1}
 =\frac{2(1+st)}{s+t}
 =-2\,\frac{1+4\Lambda}{1-4\Lambda}.
 \label{eq:interface-layer-root}
\end{equation}
Thus the roots are independent of $A_m$ and $\eta_m$, and, for fixed
prescribed $\Lambda$, are identical in both materials for Guo and
expGuo-P. At $\Lambda=1/4$, Eq.~\eqref{eq:interface-layer-poly}
is the regular limiting formulation: the reciprocal pair degenerates
into zero and infinity in the spatial matrix pencil.
\end{proposition}
The proof is given in Section~S1 of the Supplementary Material.

The reciprocal root relation~\eqref{eq:interface-layer-root} is
algebraically identical to that of the B-layer root
$K_{(\sigma)}=(2\sqrt\Lambda-\sigma)/(2\sqrt\Lambda+\sigma)$ derived by
Ginzburg for TRT advection--diffusion interface and boundary
accommodation~\cite[Eq.~(18b)]{Ginzburg2021Spurious}: with $\sigma=1$,
$K+K^{-1}=-2(1+4\Lambda)/(1-4\Lambda)$. The derivation in the present
Darcy transmission sector is given for completeness; the
$\Lambda$-controlled root structure is that of~\cite[Eq.~(18b)]{Ginzburg2021Spurious}.
For $\Lambda=3/16$, the decaying root is
$\mu_\Lambda=-7+4\sqrt3\simeq-0.07179677$ (equal to $K_{(+1)}$).
The reciprocal kinetic layers are mathematical modes of the stationary
operator; whether they are excited depends on the interface and reservoir
conditions. In the numerical tests below, they are not excited.
The role of $\Lambda$ in TRT steady solutions is established
in~\cite{GinzburgVerhaegheDHumieres2008TRT}.

\paragraph{Hydrodynamic solution}
In material $m$, for any constants $\rho_m$ and slope $q_m$,
\begin{equation}
 f_i^{(m)}(n)=e^{(m)}_i\Bigl[\rho_m+q_mn-\frac{c_{ix}\,q_m}{1-A_m}\Bigr]
 \label{eq:interface-hydro}
\end{equation}
satisfies all stationary recurrences exactly. This uses
$C_m\bm e^{(m)}=\bm e^{(m)}$ and
$C_mV_x\bm e^{(m)}=A_mV_x\bm e^{(m)}$ with $V_x=\operatorname{diag}(c_{ix})$,
the latter because $V_x\bm e^{(m)}$ is proportional to $v_i=3w_ic_{ix}$ on the
moving populations. The face flux inside material $m$ is
$J=-D_mq_m$ with $D_m=\tfrac12\eta_m(1+A_m)/(1-A_m)$, the coefficient of
Proposition~\ref{prop:pressure-diffusivity}.

\begin{proposition}[Link transmission conditions]
\label{prop:interface-matching}
Impose the exact streaming across the link $(0,1)$:
$f_i(1)=(C_Lf(0))_i$ for $c_{ix}=+1$ and $f_i(0)=(C_Rf(1))_i$ for
$c_{ix}=-1$. For the hydrodynamic solutions~\eqref{eq:interface-hydro} these
four independent relations reduce to
\begin{align}
 \eta_L\Bigl[\rho_L-\frac{A_Lq_L}{1-A_L}\Bigr]
 &=\eta_R\Bigl[\rho_R-\frac{A_Rq_R}{1-A_R}\Bigr],\\
 \eta_L\Bigl[\rho_L+\frac{q_L}{1-A_L}\Bigr]
 &=\eta_R\Bigl[\rho_R+\frac{q_R}{1-A_R}\Bigr],
\end{align}
where both density profiles $\rho_m+q_mx$ are written with the common
origin $x=0$ (node $0$ of material $L$). Their difference and sum give
\begin{equation}
 D_Lq_L=D_Rq_R=-J,\qquad
 \eta_L\Bigl(\rho_L+\frac{q_L}2\Bigr)=\eta_R\Bigl(\rho_R+\frac{q_R}2\Bigr)=:\Pi_I .
 \label{eq:interface-conditions}
\end{equation}
\end{proposition}
\begin{proof}
On the moving populations $e^{(m)}_i=(\eta_m/c_s^2)w_i$, and the ratios
between axial and diagonal weights are the same in both materials, so
each pair of crossing relations reduces to a single scalar identity. The
sum and difference follow by elementary algebra using
$D_m=\tfrac12\eta_m(1+A_m)/(1-A_m)$.
\end{proof}

The first condition is exact flux continuity. The second states that the
equilibrium stress $\eta\rho'$, extrapolated from each side to the
interface point $x_I$, is continuous. In the tested configurations the
kinetic layer modes $\mu_\Lambda^{\pm n}$ are not excited: the hydrodynamic
solutions alone satisfy all crossing relations, and in the finite
reservoir problems below the node values at the interface differ from the
extrapolated bulk profiles by less than $2\times10^{-17}$. This was
checked for the even equilibria~\eqref{eq:expGuoP-even}; equilibria with an
independent fourth moment were not examined.

\subsection{Failure of uncorrected expGuo-P}
\label{subsec:interface-failure}

\begin{corollary}[Pressure jump and loss of gauge invariance]
\label{cor:interface-jump}
With $p'=c_s^2\rho'$ extrapolated from both sides to $x_I$,
Eq.~\eqref{eq:interface-conditions} gives
\begin{equation}
 p'_R(x_I)-p'_L(x_I)=c_s^2\,\Pi_I\Bigl(\frac1{\eta_R}-\frac1{\eta_L}\Bigr).
 \label{eq:interface-jump}
\end{equation}
For Guo and IBF, $\eta_L=\eta_R=c_s^2$ and the jump vanishes identically.
For expGuo-P, $\eta_L\neq\eta_R$ whenever $z_L\neq z_R$; the jump is
proportional to the interface level $\Pi_I$ of the equilibrium stress, not
to the flux. It therefore changes under a uniform shift of the pressure
datum, and cannot be represented as a contact resistance.
\end{corollary}

Finite problems with density reservoirs (anti-bounce-back) at both
ends, $20+20$ nodes, $z_L|z_R=0.5|20$, $\nu_L=0.1$, $\Lambda=3/16$, confirm
each consequence:
\begin{itemize}
\item if $\eta(z)$ is applied to $\rho$ instead of $\rho'$, the rest state
 itself is not preserved: a current of $5.9\times10^{-3}$ (in lattice
 units, reservoirs at $\rho'=0$) appears;
\item with $\eta(z)$ applied to $\rho'$ as in~\eqref{eq:expGuoP-even}, the rest
 state $\rho'=0$ is exact, but under a reservoir difference
 $\Delta\rho'=2\times10^{-4}$ the extrapolated physical pressure jumps by
 $+3.9\,\Delta p$ at the interface and the flux is $4.4$ times that of Guo
 (which shows no jump); at $z_L|z_R=0.5|2000$ the jump reaches $+44\,\Delta p$;
\item with equal, nonzero reservoir fluctuations $\rho'_{\rm in}=\rho'_{\rm out}=10^{-4}$
 and no imposed gradient, expGuo-P produces a spurious flux
 $5.9\times10^{-7}$, of the order of the flux driven by
 $\Delta\rho'=2\times10^{-4}$; Guo gives a flux below $10^{-18}$
 (round-off).
\end{itemize}
Three ad hoc compensations (a centred body force $\rho'\nabla\eta$ with two
different weights, and a receiver-dependent even equilibrium) did not remove
the jump; they are not pursued.

\subsection{Conservative link correction}
\label{subsec:interface-correction}

On each link where $\eta$ changes, we add after streaming
\begin{equation}
 f_i(1)\;\mathrel{+}=\;3w_i\,a\quad(c_{ix}=+1),\qquad
 f_i(0)\;\mathrel{-}=\;3w_i\,a\quad(c_{ix}=-1).
 \label{eq:link-transfer}
\end{equation}
Since $\sum_{c_{ix}=\pm1}3w_i=\tfrac12$, this moves the mass $a/2$ from node
$0$ to node $1$; the total mass is conserved exactly.

\begin{proposition}[Pressure-consistent link correction]
\label{prop:link-correction}
With the transfer~\eqref{eq:link-transfer}, the first condition
of~\eqref{eq:interface-conditions} is unchanged for every $a$, and the second
becomes
\begin{equation}
 \eta_R\Bigl(\rho_R+\frac{q_R}2\Bigr)-\eta_L\Bigl(\rho_L+\frac{q_L}2\Bigr)=a.
\end{equation}
The physical pressure is continuous at $x_I$ if and only if
\begin{equation}
 a=(\eta_R-\eta_L)\,P,
 \label{eq:link-a}
\end{equation}
where $P$ is the common extrapolated density at $x_I$. In the absence of a
body force, $P$ is available exactly from either node of the link:
\begin{equation}
 P_L=\rho(0)-\frac{(1-A_L)\,j_x(0)}{2\eta_L},\qquad
 P_R=\rho(1)+\frac{(1-A_R)\,j_x(1)}{2\eta_R},
 \label{eq:link-P}
\end{equation}
using $j_x=-q\,\eta/(1-A)$ in each material and $\rho(1)=\rho_R+q_R$.
In Eq.~\eqref{eq:link-P}, $\rho$ and $j_x$ are the moments of the
pre-collision state $f^n$ at the two link nodes (the corrected state of
the previous step), not of the provisional post-streaming state. We use the $\eta$-weighted
average
\begin{equation}
 \widehat P=\frac{\eta_LP_L+\eta_RP_R}{\eta_L+\eta_R}.
 \label{eq:link-Phat}
\end{equation}
\end{proposition}
\begin{proof}
The transfer adds $\pm3w_ia$ to the crossing populations, i.e.\ it shifts
the two crossing relations by $+a$ and $-a$ respectively in the scalar form
of Proposition~\ref{prop:interface-matching}; the sum (flux) is unchanged and
the difference acquires $a$. Continuity of $c_s^2\rho'$ at $x_I$ means
$\rho_L+q_L/2=\rho_R+q_R/2=P$, which gives~\eqref{eq:link-a}.
Eq.~\eqref{eq:link-P} follows from~\eqref{eq:interface-hydro}.
\end{proof}

\paragraph{Implementation} One time step reads:
(1) on every interface link, compute $P_L$, $P_R$ from the moments of
$f^n$ by Eq.~\eqref{eq:link-P}, then $\widehat P$ and
$a=(\eta_R-\eta_L)\widehat P$;
(2) collide and stream $f^n$ to the provisional state $\tilde f^{n+1}$;
(3) set $f^{n+1}=\tilde f^{n+1}$ and apply the transfer~\eqref{eq:link-transfer}
with this $a$. The face flux across the link includes the transferred
mass $a/2$. In a uniform rest state $f^n$ has $j=0$ and $\rho'=P$ on both
sides, so $\widehat P=P$ exactly and the state is preserved; evaluating
$P_L,P_R$ on $\tilde f^{n+1}$ instead would not guarantee this.

\begin{corollary}[Rest and gauge invariance]
\label{cor:link-gauge}
For a uniform fluctuation $\rho'\equiv\delta$, $\bm j=\bm0$, one has
$P_L=P_R=\widehat P=\delta$ and $a=(\eta_R-\eta_L)\delta$, which satisfies the
corrected transmission condition: rest is exact at every pressure level.
By linearity, adding a uniform $\delta$ to the reservoir densities leaves
the flux unchanged.
\end{corollary}

\paragraph{Choice of the reconstruction}
At a steady state $P_L=P_R$, so any convex combination yields the same
fixed point. The choice matters dynamically: the arithmetic mean
$\tfrac12(P_L+P_R)$ makes the time-stepping operator unstable at strong
contrast (spectral radius $122$ for $z_L|z_R=0.5|2000$), because the
coefficient $(1-A_R)/(2\eta_R)$ grows like $z_R$. The $\eta$-weighting
of~\eqref{eq:link-Phat} keeps the coefficients bounded.

\paragraph{Flux accounting}
With the correction, the face flux at the interface must include the
transferred mass, $\Delta J_{\rm link}=a/2$ in~\eqref{eq:face-flux}.
Because $a$ is proportional to the pressure level, the populations
alone give a meaningless interface flux whose size depends on the pressure
level: in the tests below (reservoir fluctuations $\pm10^{-4}$) it is about
$2.7\times10^2$ and $2.9\times10^4$ times the true flux for $z_L|z_R=0.5|20$
and $0.5|2000$. Including $a/2$ recovers the interior flux to
below $10^{-18}$ in absolute value (round-off in double precision), i.e.\ to
all printed digits.

\subsection{Verification and scope}
\label{subsec:interface-verification}

Finite 1D problems, $20+20$ nodes, density reservoirs at both ends,
stationary states solved directly, contrasts
$z_L|z_R=0.5|20$, $0.5|2000$, $20|0.5$ and $2|200$, $\nu_L=0.1$,
$\Lambda=3/16$:
\begin{itemize}
\item the face flux (interior faces, and the interface face with
 $\Delta J_{\rm link}$) equals the Guo series flux to all printed digits,
 e.g.\ $1.626016\times10^{-7}$ for $0.5|20$ and $1.666250\times10^{-9}$ for
 $0.5|2000$;
\item the extrapolated physical pressure jump at $x_I$ is below
 $10^{-12}\,\Delta p$, against $+3.9\,\Delta p$ and $+44\,\Delta p$
 without correction;
\item with equal nonzero reservoir fluctuations the interior flux, and the
 change of flux when both reservoirs are shifted by $2\times10^{-4}$, are
 below $10^{-18}$ in the reproduced double-precision tests;
\item the spectral radius of the time-stepping operator equals that of Guo
 (the physical pressure branch); the eigenvalues with negative real part
 have modulus $0.60$ in the zone $z=0.5$ (the physical value $e^{-0.5}$)
 and $0.25$ in stiff zones, against $0.98$--$0.997$ for Guo; complex
 eigenvalues stay below $0.77$. These are sampled observations, not a
 stability proof.
\end{itemize}

\paragraph{Scope}
The correction is derived and verified for one-dimensional Darcy flow
across a lattice-aligned interface, without body force, without
transverse shear, for the even equilibria~\eqref{eq:expGuoP-even}, in the
linear regime. A direct link-by-link extension to a periodic
two-material channel with walls conserved mass, rest at nonzero pressure
and face-flux uniformity in an exploratory test, but tangential-stress
transmission, oblique interfaces, the wall--interface corner and
nonlinear flows were not analysed; no claim is made for general
Brinkman interfaces. Whether the specific transfer
\eqref{eq:link-a}--\eqref{eq:link-Phat} can be recast as one of the
interface source terms of~\cite{Ginzburg2007} has not been established.

%% file: sec6_wall_layer.tex
\section{Wall behaviour and the flux--damping trade-off}
\label{sec:wall}

This section characterizes the final scheme, expGuo-P with standard halfway
bounce-back (expGuo-P/BB), in a plane channel, and quantifies what its
stiff-mode damping costs at walls. Two one-parameter wall closures that
were designed to remove this cost are reported as documented negative
results; they are not part of the proposed scheme, and their failure
does not preclude established higher-order closures such as
B-MLI~\cite{SilvaTalonGinzburg2017} or LSOB--TRT~\cite{SilvaGinzburg2020},
whose behaviour at $z\gg1$ with the exponential collision was not tested.
Spurious kinetic boundary layers created by local reflections, and their
impact on macroscopic transport, have been analysed for TRT
advection--diffusion~\cite{GinzburgRouxSilva2015}; BF/IBF have also been validated in
two-dimensional arrays of solid and permeable
cylinders~\cite{SilvaGinzburg2015Cylinders}. The new element here is the
closed-form deficit coefficient $c_\infty$ of the expGuo-P/BB channel, not
the existence of wall layers. Transient
comparisons are given in Section~\ref{subsec:validation-startup}.

\paragraph{Setting}
A channel of $N_y$ fluid nodes, periodic in $x$, with walls at $y=0$ and
$y=N_y$ (halfway bounce-back), uniform drag $z$, driven either by a body
force $g$ or by a constant pressure gradient. The reference is the
nodal sum $Q_{\rm ref}^{\rm disc}$ of the continuous Brinkman profile with
$\delta=\sqrt{\nu_L/z}$ (Eq.~\eqref{eq:flux-references}); unless stated
otherwise $\nu_L=0.1$, $\Lambda=3/16$.

\subsection{Steady wall flux of expGuo-P with bounce-back}
\label{subsec:wall-BB}

\begin{proposition}[Frozen discrete wall layer]
\label{prop:wall-frozen}
In the steady channel, the expGuo-P/BB solution is obtained from the
Guo/BB solution with drag $z_e=2\tanh(z/2)$ and force $g'=g\,z_e/z$:
\begin{equation}
 U^{\rm expGuo\text{-}P}_n(z,g)=u^{\rm Guo}_n(z_e,g\,z_e/z),
 \qquad n=0,\dots,N_y-1.
 \label{eq:wall-equivalence}
\end{equation}
In particular, the normalized profile $U_n/(g/z)$ of expGuo-P depends on
$z$ only through $z_e<2$, and converges as $z\to\infty$ to that of
Guo/BB at $z=2$.
\end{proposition}
\begin{proof}
Proposition~\ref{prop:equivalence} identifies the odd collision of
expGuo-P with that of a Guo-type TRT scheme at $(z_e,g')$ when the
complete even equilibrium is also matched.  Here the equality with
standard Guo/BB is more restricted: for the homogeneous,
$x$-periodic, unidirectional channel the density perturbation vanishes,
so the difference in the even pressure-equilibrium weights is not
excited. The shear-sector collision matrices and halfway bounce-back
conditions therefore coincide. The reconstructed velocities agree and
$g'/z_e=g/z$ gives the same Darcy core speed. This reasoning does not
assert equivalence for arbitrary density variations or heterogeneous
interfaces.
\end{proof}

For $N_y=16$, the first three normalized nodal values of expGuo-P at
$z=20$, $200$ and $2000$ coincide with those of Guo/BB at $z_e$ to
$4\times10^{-16}$: $(0.869848,\ 1.011575,\ 0.998971)$ for $z_e\to2$.

The physical layer, by contrast, has $\delta\to0$ and
$u_{\rm Br}(y_0)/u_D=1-e^{-1/(2\delta)}\to1$. Write the half-space
profile at $z_e\to2$ as $U_n/u_D=1-\beta_\infty\mu_\infty^n$,
$|\mu_\infty|<1$, with $\beta_\infty=1-U_0/u_D$.  Its per-wall
limiting deficit is the convergent geometric series
\begin{equation}
 c_\infty=\sum_{n=0}^\infty\left(1-\frac{U_n}{u_D}\right)
 =\frac{\beta_\infty}{1-\mu_\infty}.
 \label{eq:wall-deficit}
\end{equation}
For a finite $z$, the corresponding deficit relative to the physical
Brinkman profile depends on both $z$ and $z_e$; Eq.~\eqref{eq:wall-deficit}
is its stiff-drag limit, not a function of $z_e$ alone.
In the uncorrected halfway-bounce-back channel the identity
$J=\sum_y U_y$ was verified numerically, and together with the
two exponentially localized wall layers it yields, as $z\to\infty$ and
for $N_y$ wide compared with the discrete layer,
\begin{equation}
 \frac{J}{Q_{\rm ref}^{\rm disc}}-1
 =-\frac{2c_\infty}{N_y}
 +\mathcal O\!\left(\frac{|\mu_\infty|^{N_y/2}}{N_y}\right)
 +o_z(1/N_y).
 \label{eq:wall-1overN}
\end{equation}
This is a conditional stiff-drag asymptotic, not a uniform error bound
for all $z$, $\nu_L$ and $\Lambda$.
Both constants follow in closed form from the transverse recurrence of
Section~S6 of the Supplementary Material: $\mu_\infty$ is its decaying root at $A\to0$, and the
bounce-back matching with no wall transfer, $u_D/3+H_wJ_b=0$, gives
$\beta_\infty=(1+A)/(6H_w)$ with $H_w$ the wall coefficient of the mode.
For $\nu_L=0.1$, $\Lambda=3/16$ this yields
$\mu_\infty=-0.0889331564$, $\beta_\infty=0.1301524062$ (the measured
$1-U_0/u_D=0.130152$) and $c_\infty=0.1195228609$, which predicts
$-1.4940\%$ at $N_y=16$ and $-0.3735\%$ at $N_y=64$ without any fitted
input.

\begin{figure}[ht]
 \centering
 \includegraphics[width=\textwidth]{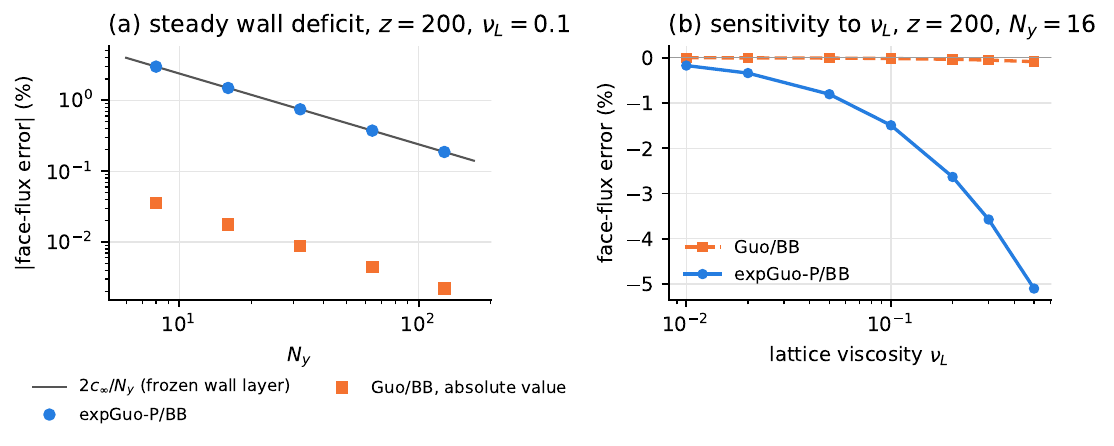}
 \caption{Steady face-flux error against $Q_{\rm ref}^{\rm disc}$ in
 the body-force channel with halfway bounce-back, $z=200$, $\Lambda=3/16$.
 (a) Magnitude versus $N_y$ at $\nu_L=0.1$; the line is the prediction
 $2c_\infty/N_y$ of Proposition~\ref{prop:wall-frozen} with
 $c_\infty=0.1195228609$; Guo/BB errors are negative and shown in absolute
 value. (b) Signed error versus $\nu_L$ at $N_y=16$.}
 \label{fig:wall-deficit}
\end{figure}

Table~\ref{tab:wall-errors} gives the face-flux errors with respect to
$Q_{\rm ref}^{\rm disc}$.
\begin{table}[htbp]
\centering
\caption{Steady face-flux errors with respect to $Q_{\rm ref}^{\rm disc}$ with bounce-back walls ($\nu_L=0.1$, $\Lambda=3/16$).}
\label{tab:wall-errors}
\begin{tabular}{@{}rrrr@{}}
\toprule
$N_y$ & $z$ & Guo/BB & expGuo-P/BB \\
\midrule
16 & 0.1  & $+0.237\%$  & $+0.231\%$ \\
16 & 2    & $-0.145\%$  & $-0.535\%$ \\
16 & 20   & $-0.163\%$  & $-1.48\%$ \\
16 & 2000 & $-0.0018\%$ & $-1.49\%$ \\
64 & 2000 & $-0.00044\%$ & $-0.374\%$ \\
\bottomrule
\end{tabular}
\end{table}
The ratio $1.49/0.374\approx4.0$ between $N_y=16$ and $64$ agrees with
Eq.~\eqref{eq:wall-1overN} with the analytic $c_\infty$. For Guo/BB the steady
wall error decreases with $z$, because its discrete layer follows the
physical one. In these channels without wall correction,
$\sum_yU_x=J$, so the nodal velocities give the same flux.
Figure~\ref{fig:wall-deficit}(a) shows the $1/N_y$ law at $z=200$; panel~(b)
shows its growth with $\nu_L$ at fixed $N_y$, through $c_\infty(\nu_L,\Lambda)$
(see also Table~S2 of the Supplementary Material).

\paragraph{Pressure-driven channel}
For a constant pressure gradient $\partial_xp'=c_s^2q$, an affine
transformation of the populations maps the steady body-force solution with
$g=-c_s^2q$ onto the pressure-driven one, with identical $\bm U$
(Section~\ref{sec:expGuoP} and the channel analysis of the supplementary
material). The profiles coincide to $8\times10^{-16}$ for
$z=0.005$--$2000$; the wall deficit above therefore applies unchanged to
pressure-driven flow. This equivalence is shown for the homogeneous
channel with halfway bounce-back only: for other TRT closures, force- and
pressure-driven solutions can
differ~\cite[Sec.~2.4.3, Eq.~(2.33)]{GinzburgVerhaegheDHumieres2008Hydro}.

\paragraph{Two one-parameter wall closures}
Proposition~\ref{prop:wall-frozen} suggests one-parameter diagonal wall
closures that fix the amplitude of the decaying wall mode; two were tested
(Section~S2 of the Supplementary Material). A closure
matching the first nodal velocity to its Brinkman value makes $U_0$ and
$\sum_yU_x$ exact but worsens the transported mass ($-2.08\%$ instead of
$-1.49\%$ at $z=2000$, $N_y=16$): it corrects an observable, not the
transport. A closure targeting the face flux makes it exact where the
required amplitude exists, but that amplitude is undefined where the flux
response changes sign, near $z\approx1.6$; the scheme is unstable at $z=2$,
and at $z=20$ and $2000$ it reintroduces weakly damped eigenvalues of
modulus $0.979$ and $0.989$. Neither closure is retained. This negative
result concerns these constructions only; multi-parameter and
flux-designed conditions in the spirit of~\cite{SilvaTalonGinzburg2017}
lie beyond this work.

\subsection{The trade-off}
\label{subsec:wall-tradeoff}

The final scheme uses standard bounce-back. Its wall behaviour and that of
Guo/BB differ along two axes that should not be conflated
(Table~\ref{tab:wall-tradeoff}).
\begin{table}[htbp]
\centering
\caption{Wall behaviour of Guo/BB and expGuo-P/BB: steady flux, stiff-mode factors and transient flux.}
\label{tab:wall-tradeoff}
\small
\begin{tabular}{@{}p{2.9cm}p{4.1cm}p{4.1cm}@{}}
\toprule
 & Guo/BB & expGuo-P/BB \\
\midrule
Steady face flux, $z\gg1$ & error $\le0.002\%$ vs.\ $Q_{\rm ref}^{\rm disc}$, $0.09\%$ vs.\ $Q_{\rm ref}^{\rm cont}$ ($z=2000$, $N_y=16$) & $-2c/N_y$: $-1.49\%$ ($N_y=16$), $-0.37\%$ ($N_y=64$) \\[2pt]
Homogeneous / Nyquist factors & $R(z)\to-1$, $-R(z)\to+1$ & $e^{-z}$, $-e^{-z}\to0$ \\
Transient face flux, $z=200$ & alternating, $+94\%$ to $-24\%$ over 40 steps & steady bias reached in 1--2 steps \\
\bottomrule
\end{tabular}
\end{table}
At steady state and strong stiffness ($z\ge200$; see Table~\ref{tab:steady-flux} for both references) Guo/BB is markedly more accurate, because
its discrete layer follows the physical one, whereas expGuo-P/BB freezes it
at $z_e\le2$ (Proposition~\ref{prop:wall-frozen}). In transients the order
is reversed: the factor $R(z)$ acts directly on the transported mass, which
for Guo alternates by order one from step to step for tens to hundreds of
steps (Section~\ref{subsec:validation-startup}, Fig.~\ref{fig:startup}). The stationary bias
of expGuo-P/BB is asymptotically $O(1/N_y)$ in the stiff regime for the
fixed tested relaxation parameters; the dominant stiff-mode contribution
to Guo/BB's transient error decays like $|R(z)|^n$ and may remain of
order one for many steps.
Which property matters depends on the application: converged steady
permeability estimates favour Guo/BB or IBF with refined wall closures,
while the tested stiff sudden-start transport favours the exponentially
damped collision. Under oscillatory driving
(Section~\ref{subsec:validation-oscillatory}) the periodic amplitude
depends on the force quadrature, whereas the slow memory of the initial
state under Guo does not.

%% file: sec7_verification.tex
\section{Verification: transported mass first, temporal damping second}
\label{sec:validation}

All computations use the linear D2Q9 operators of
Section~\ref{sec:model-observables}, with $\nu_L=0.1$ and $\Lambda=3/16$
unless stated otherwise; stationary states are obtained by solving the
linear fixed-point problem directly, and transients by time stepping
from rest. Scripts and data are listed in the supplementary material.

\subsection{Spectral and pressure-mobility checks}
\label{subsec:validation-spectral}

\begin{figure}[ht]
 \centering
 \includegraphics[width=\textwidth]{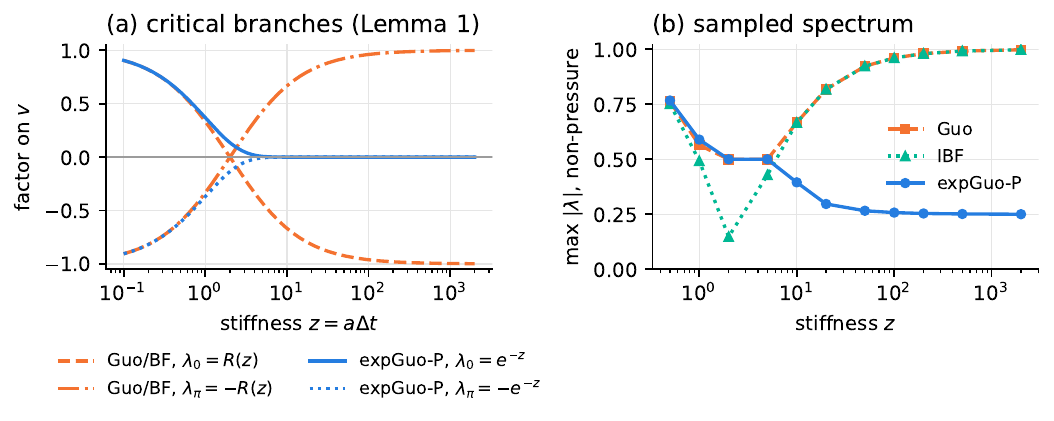}
 \caption{(a) Exact factors $\lambda_0=A$ and $\lambda_\pi=-A$ of the
 checkerboard momentum branch (Lemma~\ref{lem:staggered}): $A=R(z)=(1-z/2)/(1+z/2)$
 for Guo/BF, $A=e^{-z}$ for expGuo-P. (b) Largest eigenvalue modulus outside
 the tracked pressure branch, sampled on the fundamental triangle
 (7 rays, 250 values per ray; at $z=2,20,200,2000$ the values agree to three
 digits with the finer sampling of the table above). Sampled values, not
 uniform bounds.}
 \label{fig:branches}
\end{figure}

For the full $9\times9$ Fourier matrices $S(\bm k)C$ sampled over the
whole fundamental triangle $0\le k_y\le k_x\le\pi$ (which covers the first
Brillouin zone by symmetry), along 13 rays $\theta\in[0,\pi/4]$ up to the
edge $k_x=\pi$, corner $(\pi,\pi)$ included, with 800 values per ray, we
track the pressure (density) branch continuously from
$\lambda=1$ at $\bm k=\bm0$ and report the largest modulus of all
other eigenvalues, whatever their sign or phase
(Table~\ref{tab:spectral-radii}).
\begin{table}[htbp]
\centering
\caption{Largest eigenvalue modulus outside the pressure branch over the sampled fundamental triangle.}
\label{tab:spectral-radii}
\begin{tabular}{@{}lcccc@{}}
\toprule
$z$ & $2$ & $20$ & $200$ & $2000$ \\
\midrule
Guo/BF  & $0.500$ & $0.818$ & $0.980$ & $0.998$ \\
IBF (Eq.~(14) of \cite{SilvaTalonGinzburg2017}) & $0.148$ & $0.818$ & $0.980$ & $0.998$ \\
expGuo-P & $0.500$ & $0.297$ & $0.254$ & $0.250$ \\
\bottomrule
\end{tabular}
\end{table}
The largest modulus over all eigenvalues is $1$, reached only as
$\bm k\to\bm0$ by the density branch, so no growing mode appears on the
sampled set. For expGuo-P at $z\ge20$ the branch tracking is
unambiguous (nearest-neighbour separation above $0.5$); at $z=2$ the corner
roots form a complex-conjugate pair of equal modulus, so the ambiguity in
branch selection does not affect the reported maximum. For Guo/BF the
near-ties are exact degeneracies of equal modulus. The tracked branch is the density
branch, and at the corner $\bm k=(\pi,\pi)$ it is available in closed
form. There, propagation multiplies the axial populations by $-1$ and the
rest and diagonal populations by $+1$. Summing the populations over these
two groups, $X=\sum_{\rm axial}f_i$ and $Y=\sum_{\rm rest,\,diag}f_i$, removes
the odd parts, and since the axial fraction of the even equilibrium is
$E_a=4\eta/3$, with $s=1-1/\tau^+$ one obtains the exact invariant system
\begin{equation}
 \begin{pmatrix}X\\Y\end{pmatrix}^{n+1}=
 \begin{pmatrix}-s-(1-s)E_a & -(1-s)E_a\\ (1-s)(1-E_a) & s+(1-s)(1-E_a)\end{pmatrix}
 \begin{pmatrix}X\\Y\end{pmatrix}^{n},
 \label{eq:corner-system}
\end{equation}
with characteristic polynomial $\lambda^2-\mathcal T\lambda-s=0$,
$\mathcal T=(1-s)(1-8\eta/3)$. When its roots are real, the root tending to $1$ as
$\eta\to0$ is
\begin{equation}
 \begin{split}
 \lambda_\rho&=\frac{\mathcal T+\sqrt{\mathcal T^2+4s}}{2}
 =1-\frac83\,\frac{1-s}{1+s}\,\eta+O(\eta^2)\\
 &=1-\frac{16c_s^2}{3z}\,\frac{1-s}{1+s}+O(z^{-2})
 \end{split}
 \label{eq:corner-density}
\end{equation}
for expGuo-P ($\eta\sim2c_s^2/z$), i.e.\ $1-80/(27z)$ for $\tau^+=0.8$.
Its values $0.841964$, $0.985110$ and $0.998518$ at $z=20$, $200$,
$2000$ coincide with the tracked branch to nine digits, and the second root
$-s/\lambda_\rho$ (which tends to $|1-1/\tau^+|=0.25$) reproduces the
expGuo-P entries of the table above ($0.296925$, $0.253779$, $0.250371$)
to nine digits; at $z=2$ the two roots are complex with modulus
$\sqrt{-s}=0.5$, as in the table. This coincidence is observed on the
sampled set for these parameters; it is not a proof that the maximum over
all wavenumbers is attained at the corner. For Guo/BF ($\eta=c_s^2$) the corner
roots are complex with modulus $0.5$ for every $z$. The slow corner decay
of expGuo-P therefore belongs to the density sector, not to the momentum
branches of Theorem~\ref{thm:local-no-go}: grid-scale density
perturbations relax slowly because $\eta$ is small, at a rate that depends
on $\tau^+$. The exact Darcy mobility of both schemes is a
long-wavelength property; the finite-wavenumber density relaxation is not
fixed by it. For Guo, BF and IBF the slowest
non-hydrodynamic modes reach $|R(z)|$, in agreement with Lemma~\ref{lem:staggered};
for expGuo-P they stay at or below $0.5$, set by the even relaxation
rather than by the drag. These are sampled values for the stated
parameters, not uniform bounds; the analytic statements of
Section~\ref{sec:expGuoP} concern the subspace of Lemma~\ref{lem:staggered}.
The density branch reproduces $D_p=\tfrac12\eta(1+A)/(1-A)$ to
$7\times10^{-7}$ for Guo, expGuo and expGuo-P at $z=0.5$--$200$; with the
standard pressure equilibrium, expGuo (without the modified $\eta$) gives
$D_p/(c_s^2/z)=z/z_e$, i.e.\ $1.31$, $10$ and $100$ at $z=2$, $20$, $200$.
The transverse shear response of Proposition~\ref{prop:viscosity} agrees
with the full matrices to $4\times10^{-16}$ for $k=0.05$--$2.5$.
Figure~\ref{fig:branches} summarizes these results: panel~(a) shows the
two exact branch factors of Lemma~\ref{lem:staggered} for the
Guo/BF and expGuo-P coefficients, and panel~(b) the largest
non-pressure modulus as a function of $z$.

\subsection{Darcy flow across permeability interfaces}
\label{subsec:validation-interface}

The one-dimensional tests are reported in
Section~\ref{subsec:interface-verification}: with the link correction the
face flux equals the Guo series flux to all printed digits, the
extrapolated pressure jump is below $10^{-12}\Delta p$, rest is exact
at nonzero pressure and a uniform pressure shift leaves the flux unchanged
to round-off (below $10^{-18}$); without it, the jump reaches $+3.9\,\Delta p$ and
$+44\,\Delta p$ for $z_L|z_R=0.5|20$ and $0.5|2000$.

\subsection{Steady channel: face flux}
\label{subsec:validation-channel}

We compare the microscopic face flux in the aligned, $x$-periodic
channel at $\nu_L=0.1$, $\Lambda=3/16$, against both steady references of
Eq.~\eqref{eq:flux-references}: the nodal sum $Q_{\rm ref}^{\rm disc}$ of
the continuous Brinkman profile and its integral $Q_{\rm ref}^{\rm cont}$.
The two differ by a midpoint-quadrature effect of order $\delta/N_y$ when
the Brinkman layer is sub-grid, and neither is substituted for the other.
The counted flux $J_{\rm face}$ includes only post-collision populations
crossing fluid--fluid links of a section $x+\tfrac12$
(Section~\ref{sec:model-observables}). Guo, IBF and expGuo-P are run
with halfway bounce-back (BB). IBF/B-MLI is the microscopic implementation
of Eq.~(14), Eqs.~(24), (34)--(36) and Table~1 of
\cite{SilvaTalonGinzburg2017} assembled for this work; its B-MCLI, B-MDLI and
B-MULI variants have the same stationary solution, and their
reconstructed velocity reproduces the discrete channel equations
(37)--(39) of that work (Section~S8 of the Supplementary Material).
\begin{table}[ht]
\centering
\footnotesize
\caption{Steady face-flux error (\%) against $Q_{\rm ref}^{\rm disc}$ (top) and $Q_{\rm ref}^{\rm cont}$ (bottom), aligned channel, $\nu_L=0.1$, $\Lambda=3/16$. Last column: $Q_{\rm ref}^{\rm disc}/Q_{\rm ref}^{\rm cont}-1$ (\%). IBF/B-MLI: tested microscopic implementation (identical for its three variants).}
\label{tab:steady-flux}
\setlength{\tabcolsep}{3pt}
\begin{tabular}{@{}rrrrrrr@{}}
\toprule
$N_y$ & $z$ & Guo/BB & IBF/BB & IBF/B-MLI & expGuo-P/BB & disc/cont \\
\midrule
\multicolumn{7}{@{}l}{\emph{Against $Q_{\rm ref}^{\rm disc}$}}\\
16 & 0.1 & $+0.237$ & $-0.487$ & $-0.097$ & $+0.231$ & \\
16 & 0.5 & $+0.199$ & $-0.613$ & $-0.158$ & $+0.134$ & \\
16 & 2 & $-0.145$ & $-0.613$ & $-0.646$ & $-0.535$ & \\
16 & 20 & $-0.163$ & $-0.232$ & $-0.828$ & $-1.484$ & \\
16 & 200 & $-0.018$ & $-0.025$ & $-0.709$ & $-1.494$ & \\
16 & 2000 & $-0.0018$ & $-0.0025$ & $-0.696$ & $-1.494$ & \\
64 & 2 & $-0.036$ & $-0.152$ & $-0.160$ & $-0.132$ & \\
64 & 20 & $-0.041$ & $-0.058$ & $-0.207$ & $-0.371$ & \\
64 & 2000 & $-0.0004$ & $-0.0006$ & $-0.174$ & $-0.374$ & \\
\midrule
\multicolumn{7}{@{}l}{\emph{Against $Q_{\rm ref}^{\rm cont}$}}\\
16 & 0.1 & $+0.817$ & $+0.088$ & $+0.481$ & $+0.811$ & $+0.578$ \\
16 & 0.5 & $+1.276$ & $+0.455$ & $+0.915$ & $+1.210$ & $+1.075$ \\
16 & 2 & $+1.338$ & $+0.863$ & $+0.830$ & $+0.942$ & $+1.485$ \\
16 & 20 & $+0.717$ & $+0.647$ & $+0.046$ & $-0.616$ & $+0.881$ \\
16 & 200 & $+0.263$ & $+0.255$ & $-0.431$ & $-1.218$ & $+0.280$ \\
16 & 2000 & $+0.087$ & $+0.086$ & $-0.608$ & $-1.407$ & $+0.088$ \\
64 & 2 & $+0.328$ & $+0.211$ & $+0.203$ & $+0.231$ & $+0.363$ \\
64 & 20 & $+0.178$ & $+0.161$ & $+0.011$ & $-0.153$ & $+0.219$ \\
64 & 2000 & $+0.022$ & $+0.021$ & $-0.152$ & $-0.351$ & $+0.022$ \\
\bottomrule
\end{tabular}
\end{table}
Against $Q_{\rm ref}^{\rm disc}$, Guo/BB and IBF/BB are the most accurate in
stiff channels, expGuo-P/BB follows the analytic deficit $-2c_\infty/N_y$
(Section~\ref{subsec:wall-BB}), and IBF/B-MLI lies between them for
$z\ge20$. Against $Q_{\rm ref}^{\rm cont}$ the ranking changes for moderate
stiffness: at $z=20$, $N_y=16$ the errors are $+0.72\%$ (Guo/BB), $+0.05\%$
(IBF/B-MLI) and $-0.62\%$ (expGuo-P/BB). The steady advantage of Guo/BB is
therefore unambiguous only in the strongly stiff cases ($z\ge200$), where
the two references nearly coincide. All errors decrease as $1/N_y$ in the
stiff limit; the asymptote $-2c_\infty/N_y$ refers to
$Q_{\rm ref}^{\rm disc}$.

For IBF/B-MLI the counted flux differs from the sum of
reconstructed nodal velocities $\sum_yU_y=\tfrac12\sum_y(j+j^\star)$.
Let $W$ be the $x$-moment of the post-collision populations sent along
links cut by the walls and $R_{\rm in}$ that of the populations
returned by the closure. Streaming gives $\sum_y j=\sum_y j^\star-W+R_{\rm
in}$ and $J_{\rm face}=\sum_y j^\star-W$, hence, at a stationary point,
\begin{equation}
 J_{\rm face}-\sum_y U_y=-\frac{W+R_{\rm in}}{2}.
 \label{eq:bmli-flux-identity}
\end{equation}
Bounce-back gives $R_{\rm in}=-W$ and the two quantities coincide; for
B-MLI they do not: at $N_y=16$ the sum $\sum_yU_y$ is within $-0.0017\%$
of $Q_{\rm ref}^{\rm disc}$ at $z=2000$, while $J_{\rm face}$ is $-0.696\%$
off.

The face flux remains the conservative inter-column current with
this closure. The closure writes only the populations of the boundary
node; it reads neighbouring values (the population just arrived along the
link and velocities along the wall normal) but removes mass from no other
node. With $M_x$ the mass of column $x$, one step therefore satisfies
exactly
\begin{equation}
 M_x^{n+1}-M_x^n=J^n_{x-1/2}-J^n_{x+1/2}+S^n_x ,
 \label{eq:column-balance}
\end{equation}
where $J$ is the streaming transfer across fluid--fluid links and $S_x$
the local mass source of the closure. The tested implementation is
not mass-conserving for arbitrary states: a unit perturbation of a single
population changes the total mass by up to $0.70$, $0.62$ and $0.84$
(B-MCLI, B-MDLI, B-MULI; $z=20$, $N_y=16$), against $0$ for bounce-back.
At the stationary point, however, $S_x$ vanishes at each wall separately to
a relative $10^{-17}$, so that Eq.~\eqref{eq:column-balance} identifies
$J_{\rm face}$ as the steady mass flow. This statement concerns the tested
implementation; it is not a refutation of the documented velocity
accuracy of the closure. The time stability of the available microscopic
B-MLI prototypes is not established, so no B-MLI transient is reported in
Section~\ref{subsec:validation-startup}.

\subsection{Sudden start: transported mass}
\label{subsec:validation-startup}

A channel with $N_y=16$, initially at rest, is driven from $t=0$ by a
constant body force. The face flux of the step $n\to n+1$ is compared with
the exact Brinkman flux $Q_{\rm exact}(t_{n+1})$, computed from the Fourier
series of the continuous solution sampled at the nodes (nodal-sum
reference, as $Q_{\rm ref}^{\rm disc}$). The plateaus of expGuo-P/BB below
therefore tend to $-2c_\infty/N_y$; against the integrated reference they
would be $-1.22\%$ instead of $-1.49\%$ at $z=200$
(Table~\ref{tab:steady-flux}).

\begin{figure}[t]
 \centering
 \includegraphics[width=\textwidth]{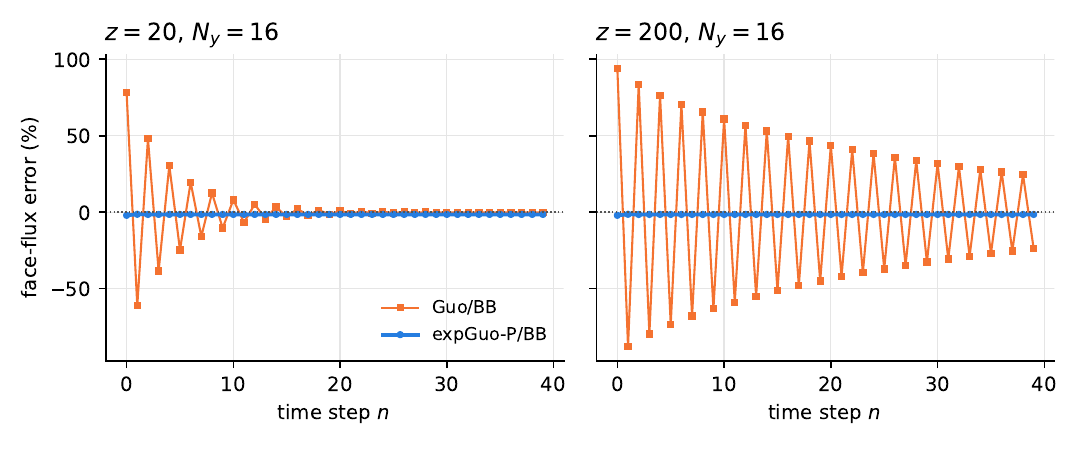}
 \caption{Sudden start in a stiff channel ($N_y=16$, $\nu_L=0.1$,
 $\Lambda=3/16$), $z=20$ (left) and $z=200$ (right): relative error of the
 net fluid-link population transfer during step $n\to n+1$, normalized by
 the nodal-sum Brinkman reference at $t_{n+1}$. Step-averaged reference
 checks are reported in the text.}
 \label{fig:startup}
\end{figure}

Relative face-flux errors are given in Table~\ref{tab:startup-force}.
\begin{table}[ht]
\centering
\small
\caption{Sudden start of the body-force-driven channel ($N_y=16$,
$\nu_L=0.1$, $\Lambda=3/16$): relative error of the face flux during
step $n\to n+1$ against the nodal-sum exact flux at $t_{n+1}$.}
\label{tab:startup-force}
\setlength{\tabcolsep}{4pt}
\begin{tabular}{@{}rlrrrrr@{}}
\toprule
$z$ & Scheme & $n=0$ & $n=1$ & $n=4$ & $n=9$ & $n=39$ \\
\midrule
20  & Guo/BB      & $+78.05\%$ & $-61.23\%$ & $+30.49\%$ & $-10.37\%$ & $-0.18\%$ \\
20  & expGuo-P/BB & $-2.07\%$  & $-1.40\%$  & $-1.48\%$  & $-1.48\%$  & $-1.48\%$ \\
200 & Guo/BB      & $+93.89\%$ & $-88.08\%$ & $+76.40\%$ & $-63.20\%$ & $-23.89\%$ \\
200 & expGuo-P/BB & $-2.08\%$  & $-1.41\%$  & $-1.49\%$  & $-1.49\%$  & $-1.49\%$ \\
\bottomrule
\end{tabular}
\end{table}
In the sampled cases, comparing instead with the step average
$\int_{t_n}^{t_{n+1}}Q_{\rm exact}\,\mathrm dt$ changes only the first step
(Guo $+87.4\%$ and $+94.9\%$, expGuo-P $+3.1\%$ and $-1.6\%$ at $z=20$ and
$200$). In this body-force-driven channel the error of the Guo
face flux alternates in sign from step to step, with envelope
$|R(z)|^n$ set by the homogeneous branch
(Remark~\ref{rem:nyquist-observable}); the computed flux itself remains positive (at $z=200$ the
first two fluxes are $1.94$ and $0.12$ times the reference), while expGuo-P reaches its steady bias within two steps
(Fig.~\ref{fig:startup}). The reconstructed velocity $\bm U$, which averages
pre- and post-collision states, hides this alternation: measured with
$\bm U$, the Guo error at the same steps is of order $1\%$.

\subsection{Pressure-driven start and parameter sensitivity}
\label{subsec:validation-pressure}

\paragraph{Pressure-driven start}
A periodic Darcy column of $N_x=64$ nodes (no body force, no walls) starts
from the rest equilibrium of each scheme with $\rho'=\epsilon\cos kx$,
$k=2\pi/N_x$. The reference is the exact solution of the linear unsteady
equations with inertia, $\partial_t\rho=-\partial_xj$,
$\partial_tj=-c_s^2\partial_x\rho-zj$, for the same mode; the face flux of
step $n\to n+1$, projected on $\sin k(x+\tfrac12)$, is compared with the
integral of the reference flux over that step.

The first step is explicit. At rest equilibrium the odd part
vanishes, the collision leaves the populations unchanged when $g=0$, and the
populations crossing the face $x+\tfrac12$ carry
$J^0_{x+1/2}=\tfrac12\eta(\rho_x-\rho_{x+1})$. Its ratio to the Darcy flux
$(c_s^2/z)(\rho_x-\rho_{x+1})$ is $\eta z/(2c_s^2)$: $z/2$ for the
trapezoidal schemes ($\eta=c_s^2$), and $z_e/2=\tanh(z/2)$ for expGuo-P.
The pressure-consistent equilibrium thus fixes the population transfer
from the first step, independently of the momentum update. Importantly,
these exact factors compare with the discrete steady Darcy-law
flux using the same density difference. They are not the percent errors
against the unsteady, step-averaged continuum reference reported next;
that reference includes an inertial startup and a finite-wavenumber
difference between the discrete gradient and $\partial_x\rho$.

\begin{figure}[ht]
 \centering
 \includegraphics[width=\textwidth]{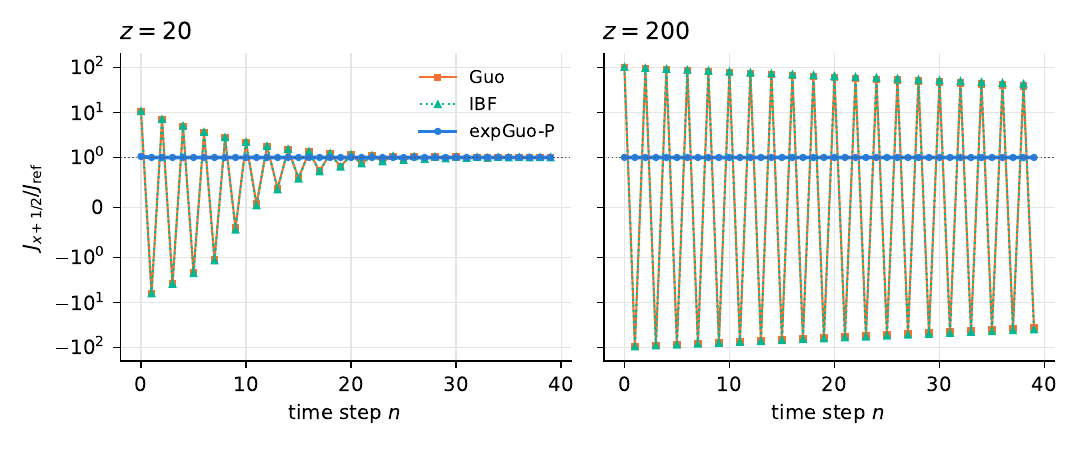}
 \caption{Pressure-driven start of a periodic Darcy column ($N_x=64$,
 $\nu_L=0.1$, $\Lambda=3/16$), $z=20$ (left) and $z=200$ (right): ratio of
 the net fluid-link population transfer during step $n\to n+1$ to the
 step-averaged exact flux of the linear unsteady equations with inertia
 (symmetric logarithmic scale). Guo and IBF nearly coincide.}
 \label{fig:startup-pressure}
\end{figure}

Table~\ref{tab:startup-pressure} and Fig.~\ref{fig:startup-pressure}
give the ratio of the computed face flux to the step-averaged reference
flux, $J/J_{\rm ref}$ (so that $J/J_{\rm ref}-1$ is the relative error).
\begin{table}[ht]
\centering
\small
\caption{Pressure-driven start of a periodic Darcy column ($N_x=64$,
$\nu_L=0.1$, $\Lambda=3/16$): ratio $J/J_{\rm ref}$ of the face flux
during step $n\to n+1$ to the step-averaged exact flux.}
\label{tab:startup-pressure}
\setlength{\tabcolsep}{4pt}
\begin{tabular}{@{}rlrrrrr@{}}
\toprule
$z$ & Scheme & $n=0$ & $n=1$ & $n=4$ & $n=9$ & $n=39$ \\
\midrule
20  & Guo      & $10.52$  & $-6.33$  & $4.95$  & $-0.407$ & $0.997$ \\
20  & IBF      & $10.52$  & $-6.34$  & $4.99$  & $-0.447$ & $0.997$ \\
20  & expGuo-P & $1.052$  & $1.001$  & $1.001$ & $1.001$  & $1.001$ \\
200 & Guo      & $100.5$  & $-95.6$  & $90.6$  & $-77.9$  & $-35.8$ \\
200 & IBF      & $100.5$  & $-95.7$  & $91.4$  & $-79.7$  & $-39.9$ \\
200 & expGuo-P & $1.005$  & $1.001$  & $1.001$ & $1.001$  & $1.001$ \\
\bottomrule
\end{tabular}
\end{table}
Against the reference at $t_{n+1}$ instead of the step average, the first
expGuo-P error is $-0.03\%$ ($z=20$) and $-0.04\%$ ($z=200$); the
difference at $n=0$ is the sub-step inertial ramp of the reference. The
Guo and IBF fluxes alternate with the envelope $|R(z)|^n$; at $z=200$ they
are still about $36$--$40$ times the reference flux in magnitude, and of
opposite sign, after $40$ steps, although both
schemes have the exact long-time Darcy mobility
(Proposition~\ref{prop:pressure-diffusivity}). Unlike the body-force channel, the
pressure start produces a genuine reversal of the transported flux at
alternate steps. In this one-dimensional mode the odd non-hydrodynamic
moments are not excited, and at fixed $\nu_L$ the Guo and expGuo-P
responses do not depend on $\Lambda$ to the digits shown. This does not
extend to IBF, whose even relaxation rate $\tau_{+,\star}(z,\Lambda)$
changes the subsequent transient: at $z=200$ its step-39 ratio
$J/J_{\rm ref}$ varies from $-42.4$ ($\Lambda=1/12$) to $-35.8$
($\Lambda=3/8$). The first-step factor is independent of $\Lambda$ for all
three schemes, being set by the initial even equilibrium. For
$\nu_L=0.01$ and $0.5$ the expGuo-P errors stay within $0.6\%$.

\paragraph{Sensitivity of the channel start to $\nu_L$ and $\Lambda$}
For the sudden start of Section~\ref{subsec:validation-startup}
($z=200$, $N_y=16$), the face-flux errors for $\nu_L\in\{0.01,0.1,0.5\}$
and $\Lambda\in\{1/12,3/16,1/4\}$ are given in Table~S2
of the Supplementary Material. The first step is $+93.9\%$ (Guo/BB) and
$-2.08\%$ (expGuo-P/BB) in all cases. The expGuo-P/BB value at $n=39$
equals its steady value, i.e.\ the frozen wall deficit of
Proposition~\ref{prop:wall-frozen} at the corresponding $(\nu_L,\Lambda)$;
it grows with $\nu_L$, from $-0.17\%$ to $-5.10\%$ at $\Lambda=3/16$, while
Guo/BB remains within $0.13\%$ at steady state. The transient advantage of
expGuo-P/BB therefore comes with a steady wall bias that must be weighed
against $\nu_L$ and $N_y$.

\subsection{Oscillatory driving}
\label{subsec:validation-oscillatory}

Following~\cite[Sec.~4]{GinzburgVerhaegheDHumieres2008Hydro}, the channel
of Section~\ref{subsec:validation-channel} was also driven from rest by a
uniform sinusoidal force (Section~S4 of the
Supplementary Material). In the homogeneous core and the stiff limit, the
face-flux gain tends to $\omega/\sin\omega$ for Guo and IBF with a
point-sampled force, and to $(\omega/2)/\sin(\omega/2)$ for expGuo-P;
feeding the Guo collision with the endpoint-averaged force gives the
expGuo-P value, so the large amplitude errors of the point-forced Guo test
are a quadrature effect. The quadrature does not alter the homogeneous
factor $R(z)$: in the tested configurations the slow relaxation of the
initial state persists for Guo/BB (about $140$ steps at $z=200$), whereas
expGuo-P/BB satisfies the transient criterion from the first step. At long
periods the expGuo-P/BB amplitude is dominated by its frozen wall deficit
of about $-1.5\%$.

%% file: sec8_9_scope_conclusions.tex
\section{Scope, limitations and relation to previous work}
\label{sec:scope}

\subsection{What the spectral results establish}
\label{subsec:scope-spectral}

Lemma~\ref{lem:staggered}, Proposition~\ref{prop:pressure-diffusivity},
Corollary~\ref{cor:mobility-nyquist} and Theorem~\ref{thm:local-no-go}
concern the linearized D2Q9 collisions of the class $\mathfrak B$
(Definition~\ref{def:class}) in a periodic homogeneous medium. They show
that Guo, BF and IBF share the factors $R(z)\to-1$ and $-R(z)\to+1$, that
the long-wavelength pressure mobility is $D_p=\tfrac12\eta(1+A)/(1-A)$, and
that within wavenumber-independent one-step residual corrections
$T=I+D(G-I)$ the Nyquist residual
is $2D_p/\eta$ times the homogeneous one. The obstruction requires
$\theta_z=2D_p/\eta\to0$ and a uniform bound on $T_z(\bm0)$; the uniform
power bound on $T_z(\pi,0)$ is needed only for the quantitative lower
estimate, not for the impossibility itself (Remark~\ref{rem:power-bound}).
It excludes uniform geometric damping in that class only. It does not apply to non-local or multi-step schemes, to a
modified propagation, or to collisions outside $\mathfrak B$; expGuo-P
itself escapes it through its equilibrium-pressure coefficient
($\theta_z\to1$). Within its hypotheses it also covers Guo-forced TRT
volume penalization in uniformly masked regions~\cite{CuiWangYaoLiuYu2022},
where $z=\chi\Delta t/\eta_{\rm VP}$ can be very large; whether the resulting
weakly damped branches affect the computed obstacle forces was not
examined. The exact-streaming hypothesis is essential to the checkerboard
identity. The volume-penalization scheme of Guo, Cui and
Liu~\cite{GuoCuiLiu2018} propagates with a Lax--Wendroff step of Courant
number $\sigma$~\cite[Eq.~(24)]{GuoCuiLiu2018}, whose symbol at $k=\pi$ is
$1-2\sigma^2$; on $\bm v$ this gives, by our deduction,
$\lambda_\pi=(1-2\sigma^2)R(z)$, while the homogeneous factor remains $R(z)$.
Such modified propagation lies outside the stated obstruction when
$\sigma\ne1$, in the same way as fractional propagation~\cite{Qian1997Fractional};
it does not by itself damp the homogeneous branch, and its pressure
mobility was not examined. Likewise, the delayed bounce-back proposed to
suppress staggered solutions~\cite[Eq.~(5.30)]{GinzburgVerhaegheDHumieres2008TRT},
with possible adverse effects on conservation and stability, uses
information from an earlier time level and is not covered by the
one-step, original-state framework of Theorem~\ref{thm:local-no-go}. Related damping strategies outside the lattice
Boltzmann framework, namely the wavenumber-dependent artificial diffusion
and semi-implicit penalization of~\cite{KouEtAl2022} and the selective
frequency damping of~\cite{KouFerrer2023}, which enlarges the state space
with a filtered variable, are not excluded by Theorem~\ref{thm:local-no-go}:
the theorem concerns wavenumber-independent residual corrections acting on
the original lattice state. Whether such strategies preserve the discrete
Darcy mobility and the face transport of a TRT scheme is not addressed
here. The residual estimate places $1$ in an $O(1/z)$
pseudospectrum; it does not by itself identify an eigenvalue for
non-normal corrections.

\subsection{Bulk viscosity and walls}
\label{subsec:scope-viscosity}

The long-wavelength transverse-shear coefficient of expGuo-P is
$\nu_L z/z_e$ (Proposition~\ref{prop:viscosity}): it is accurate to
$z^2/12$ where the Brinkman layer is resolved ($z\le\nu_L$) and grows
linearly with $z$ beyond. Within D2Q9 collisions that keep $\tau_+$ and
modify only the odd equilibrium, this coefficient cannot be corrected
isotropically (Proposition~\ref{prop:third-moment}); matching all steady
Brinkman coefficients instead drives $\tau_+\to\tfrac12$. Richer velocity
sets were not examined. At walls with halfway bounce-back, the steady
discrete layer of expGuo-P is frozen at that of Guo with drag
$z_e\le2$ (Proposition~\ref{prop:wall-frozen}), which produces a flux
deficit $-2c_\infty/N_y$ in stiff channels, with $c_\infty$ given in closed
form; this is a stiff-limit asymptotic for the tested relaxation
parameters, not a uniform bound. Two one-parameter diagonal wall closures
did not remove this deficit without losing well-posedness, stability or
stiff damping (Section~\ref{sec:wall}); this negative result concerns the
tested constructions only and does not extend to higher-order closures
such as B-MLI~\cite{SilvaTalonGinzburg2017} or
LSOB--TRT~\cite{SilvaGinzburg2020}. The equivalence between pressure- and
body-force driving shown here holds for the homogeneous aligned channel;
in heterogeneous pore-scale media the two protocols can differ
substantially~\cite{YangWang2023}. In the Guo/BB and expGuo-P/BB tests, sub-grid wall shear
stress is not resolved; no general statement is made about
IBF/B-MLI wall-stress accuracy.

\subsection{Interfaces}
\label{subsec:scope-interface}

The link correction of Section~\ref{sec:interface} is derived and
verified for one-dimensional linear Darcy flow across a lattice-aligned
interface, without body force and without transverse shear. A preliminary two-dimensional test with an exploratory wall closure
confirmed selected conservation invariants, but that closure was later
rejected on the basis of the transported face flux; the test therefore
does not validate the final scheme with combined walls and interfaces.
Tangential-stress transmission, oblique interfaces, wall--interface
corners and nonlinear flows were not analysed. Applying the correction
to general Brinkman interfaces is therefore not justified by the
present results.

\subsection{Relation to previous work}
\label{subsec:scope-prior}

This work builds on the following results: the
staggered invariants of TRT schemes and the solutions oscillating between
successive time steps that bounce-back, CLI and MR1 walls
support~\cite[Sec.~5.4]{GinzburgVerhaegheDHumieres2008TRT}, and the
suppression of staggered invariants by modified
propagation~\cite{Qian1997Fractional}; the forcing schemes
themselves~\cite{GuoZhengShi2002} and their second-order asymptotic
equivalence under hydrodynamic scaling~\cite{SuzukiInamuroYoshino2020};
the role of $\Lambda$ in steady TRT solutions and the exact recurrence
approach~\cite{GinzburgVerhaegheDHumieres2008TRT,Ginzburg2008Brinkman};
microscopic matching across discontinuous collision components, including
discontinuous equilibria~\cite[Eqs.~(38)--(49)]{Ginzburg2007}, of which
our link correction is a specialization; exact Darcy transmission for
BF/IBF in series, the IBF eigenvalue transform and Brinkman interface
analysis~\cite{GinzburgSilvaTalon2015}; and exact discrete channel
solutions with advanced wall closures, including the discrete-channel
viscosity~\cite{SilvaTalonGinzburg2017}; local second-order TRT boundary
closures~\cite{SilvaGinzburg2020}; and the insufficiency of the standard
D2Q9 moments for a variable sound speed, which motivates richer velocity
sets~\cite{Looije2018}; exact TRT channel solutions and force- and
pressure-driven pulsatile channel tests~\cite{GinzburgVerhaegheDHumieres2008Hydro};
mass-balance, corrective-flux and additive-constant issues in TRT boundary
and interface schemes~\cite{GinzburgSilva2021}; and the exact exponential
integration of a linear drag, its contrast with the trapezoidal factor,
and the observation that an exact local collision may degrade the
hydrodynamics after streaming~\cite{Dellar2013}. What is proposed here is
the combination of the exponential factor with the pressure-consistent
equilibrium within the TRT operator, and the quantification of its
consequences. The spectral tools themselves (eigenvector projection on
observables~\cite{WissocqSagautBoussuge2019}, exact TRT recurrences and
kinetic-parameter stability
analysis~\cite{Ginzburg2012Truncation,KuzminGinzburgMohamad2011}, the
$\Lambda$-controlled boundary-layer root~\cite{Ginzburg2021Spurious}) and
comparative stability studies of forcing
models~\cite{Krivovichev2019,KhazaeliNazariZadehgol2019} are prior work,
as are the recurrence equations and ``magic'' collision
numbers~\cite{dHumieresGinzburg2009}, the steady-state TRT formulation with
conjugate interface schemes~\cite{Ginzburg2021Steady}, the Guo-forced
volume-penalization lattice Boltzmann
methods~\cite{BenamourLibergeBeghein2015,BenamourLibergeBeghein2020,CuiWangYaoLiuYu2022}
and the spurious high-frequency oscillations of computed forces reported
with them, attributed by the authors to the solid boundary jumping from one
cell to the next~\cite{BenamourLibergeBeghein2020} and to population jumps
when a node changes status, reduced by stress integration with
extrapolated populations~\cite{LibergeBeghein2024} (moving-interface
mechanisms; their relation to the homogeneous branches identified here has
not been established), the distinction
between raw and physical momentum in Brinkman
schemes~\cite{Ginzburg2016Comment}, kinetic boundary layers and their effect
on transport~\cite{GinzburgRouxSilva2015}, adjustable pressure
equilibria~\cite{MengWangYangGuo2018,LiuZhangMinWu2025,GusevKarlin2026}, and
ghost-mode filtering of TRT~\cite{YuEtAl2026PTRT}; the two 2026
references are preprints. Analytic von Neumann stability bounds for TRT,
including the optimal subclass $\Lambda=1/4$, were obtained for scalar
advection--diffusion~\cite{GinzburgDHumieresKuzmin2010}; that optimum is not
transferred here to the Brinkman momentum equation, whose odd moment is not
conserved. For the Brinkman equation itself, the accuracy found
empirically at $\Lambda=3/8$ with volume penalization~\cite{BenamourLibergeBeghein2020}
coincides with the vanishing of the BF viscosity correction
$\delta(B,\Lambda)=B(8\Lambda-3)/12$~\cite[Eq.~(8)]{SilvaGinzburg2015Cylinders},
for which the IBF transformation of Eq.~(14) of~\cite{SilvaTalonGinzburg2017}
reduces to the identity. Linear stability and hydrodynamic consistency of the discrete
velocity Boltzmann equations were analysed before space--time
discretization~\cite{MassetWissocq2020}; the present results concern the
fully discrete collision--streaming operator $T_z(\bm k)$. Finally, the
preconditioned TRT smoothers of~\cite{JiLuo2026} (preprint) damp odd
moments of a steady-state iteration that is not physical time stepping,
and are therefore distinct from the transient damping studied here. In the TRT
volume-penalization method of Cui et al.~\cite{CuiWangYaoLiuYu2022},
obstacles are modelled by the force $-\chi\rho(\bm u-\bm U_O)/\eta_{\rm VP}$
(their penalization parameter, not our pressure coefficient $\eta$), with
$\eta_{\rm VP}$ as small as $10^{-8}$; in a uniformly masked region with
$\bm U_O=\bm 0$ this is a Darcy drag with $z=\chi\Delta t/\eta_{\rm VP}$,
and their implicit velocity correction gives the homogeneous factor $R(z)$,
as does the implicit half-force velocity of Benamour et
al.~\cite{BenamourLibergeBeghein2020}. This is our derivation from their
updates, not a spectral result reported by these authors. Beyond the
lattice Boltzmann framework, the dispersion, dissipation and stability of
volume penalization have been analysed for high-order flux-reconstruction
schemes~\cite{KouEtAl2022}, and exact integration of penalization
subproblems within an operator splitting is discussed
in~\cite{KouFerrer2023}, following Piquet et
al.~\cite{PiquetRousselHadjadj2016}. Postma and
Silva~\cite{PostmaSilva2020} formulated a generic even/odd representation
of TRT forcing and identified how a second velocity moment of forcing
alters viscosity-independent steady errors. Their analysis addresses
steady incompressible forcing errors rather than a uniform high-$z$
temporal damping obstruction.
The contributions claimed here
are: the continuation of the staggered branch under stiff drag and its
exact link with the pressure mobility (Corollary~\ref{cor:mobility-nyquist})
leading to the conditional obstruction; the pressure-consistent
exponential collision and its exact shear and pressure coefficients; the
specialization of conservative link matching to the coefficient $\eta(z)$
with pressure-gauge consistency; and the quantified steady--transient
trade-off measured on the transported mass. The survey of
exponential forcing schemes and permeability-dependent pressure
equilibria is not exhaustive.

\subsection{Not addressed}
\label{subsec:scope-not}

The analysis is linear; the quadratic equilibrium terms, Forchheimer drag,
non-Newtonian viscosity, spatially non-uniform forcing and unsteady
forcing beyond the uniform single-frequency test of
Section~\ref{subsec:validation-oscillatory} were not treated. In particular,
at finite velocity amplitude the pressure-consistent coefficient $\eta$ of
Eq.~\eqref{eq:expGuoP-even} differs from the physical pressure coefficient
$c_s^2$ (Definition~\ref{def:observables}), and a conventional quadratic
velocity equilibrium may then introduce stiffness-dependent nonlinear
inconsistencies; a consistent extension of the nonlinear equilibrium and
forcing moments is required for finite-amplitude flows and lies beyond the
scope of the present study. Stability
statements are sampled spectra for the listed parameters, not uniform
bounds. Temporal comparisons use sudden starts and a uniform sinusoidal
forcing of the aligned channel; nonlinear pulsatile flows and
non-uniform oscillatory pressure gradients were not evaluated.

\section{Conclusions}
\label{sec:conclusions}

We have analysed stiff Darcy drag in linear D2Q9 two-relaxation-time
lattice Boltzmann schemes and reached three results.

\paragraph{A conditional spectral obstruction}
The trapezoidal drag treatment shared by Guo, BF and IBF keeps a
homogeneous momentum factor $R(z)\to-1$ and a Nyquist factor
$-R(z)\to+1$, independently of the relaxation times. For
wavenumber-independent residual corrections of the form defined in
Section~\ref{sec:spectral-obstruction}, the Nyquist residual is exactly
$2D_p/\eta$ times the homogeneous residual of the corrected update, with
$D_p$ evaluated for the underlying collision--streaming operator, so that exact Darcy pressure
mobility with the standard pressure equilibrium is incompatible with
uniform geometric damping of the stiff momentum mode, under explicit
boundedness hypotheses.

\paragraph{A pressure-consistent exponential collision}
Replacing $R(z)$ by $e^{-z}$ and the equilibrium pressure by
$\eta=c_s^2\,2\tanh(z/2)/z$ restores the long-wavelength Darcy mobility
$c_s^2/z$ exactly and damps both stiff branches. Its long-wavelength
shear coefficient is $\nu_L z/z_e$, exact in closed form; across
permeability interfaces a conservative link transfer restores the physical
pressure and gauge invariance in one-dimensional Darcy flow.

\paragraph{A quantified trade-off}
With bounce-back walls the steady discrete layer of the exponential
scheme is frozen, giving a stiff-limit flux deficit $-2c_\infty/N_y$
($-1.49\%$ at $N_y=16$, against the nodal reference), whereas Guo/BB is
nearly exact at steady state in the strongly stiff tested channels; at
moderate stiffness the steady ranking depends on the reference flux.
Measured on the transported mass, the order is reversed in transients: in
a sudden start at $z=200$ the relative error of the Guo/BB face flux
alternates from $+94\%$ to $-88\%$ and is still $24\%$ off after $40$ steps, while the
exponential scheme reaches its steady bias within two steps. In a
pressure-driven start the contrast is sharper: the first-step face flux
of the trapezoidal schemes is $z/2$ times the Darcy flux, that of the
exponential scheme $\tanh(z/2)$ times. The steady wall bias of the
exponential scheme grows with $\nu_L$ ($-0.17\%$, $-1.49\%$ and $-5.10\%$
for $\nu_L=0.01$, $0.1$, $0.5$ at $N_y=16$, $z=200$). The
reconstructed nodal velocity hides this oscillation, which is why the
transported mass must be the reference observable in stiff porous-media
simulations.

The improvement is dynamical, not a uniform gain in steady accuracy.
In the stationary channel benchmark, IBF/B-MLI reproduces the nodal
velocity sum very accurately but its counted fluid-link flux has a
stiff-limit error of $-0.70\%$ at $N_y=16$, between those of Guo/BB and
expGuo-P/BB; the difference between the two observables is given
exactly by the momentum returned by the wall closure, and a column mass
balance identifies the counted flux as the steady mass flow of the tested
implementation
(Section~\ref{subsec:validation-channel}). No transient-stability
conclusion is drawn from that stationary benchmark.

Extending this analysis to curved and oblique boundaries,
two-dimensional Brinkman interfaces, nonlinear and pulsatile flows, and
richer velocity sets capable of an isotropic viscosity correction
remains open.